\documentclass [12pt] {article}

\usepackage[utf8]{inputenc}
\usepackage{amssymb} 
\usepackage{amsmath} 
\usepackage{mathrsfs} 
\usepackage{blindtext}
\usepackage[utf8]{inputenc}
\usepackage[english]{babel}  
\usepackage{graphicx}
\usepackage{physics}
\usepackage[toc,page]{appendix} 
\usepackage{url}
\usepackage{mathtools}
\usepackage{setspace}
\usepackage{subfig}
\usepackage{pdfpages}
\usepackage{afterpage}
\usepackage{enumitem}
\usepackage{float}
\usepackage{enumerate}
\usepackage{enumitem, kantlipsum}
\usepackage{multirow}
\usepackage{natbib}
\usepackage{tabularx}
\usepackage{threeparttable}
\usepackage{booktabs, threeparttable, amsmath, amssymb}

\usepackage{hyperref}
\hypersetup{
    colorlinks=true,
    linkcolor=blue,
    filecolor=magenta,
    citecolor=black,
    urlcolor=cyan
}

\newcommand{\comment}[1]{}

\usepackage[margin=1in]{geometry} 
\newlength\mystoreparindent

\usepackage{chngcntr}
\counterwithout{equation}{section}

\long\def\/*#1*/{}

\newtheorem{thm}{Theorem}  
          
\newtheorem{defi}[thm]{Definition}  
\newtheorem{lem}[thm]{Lemma}
\newtheorem{assum}[thm]{Assumption}
\newtheorem{exmpl}[thm]{Example}

\newenvironment{proof}[1][Proof]{\begin{trivlist}
\item[\hskip \labelsep {\bfseries #1}]}{\end{trivlist}}

\numberwithin{thm}{section}
\numberwithin{prf}{section}
\numberwithin{equation}{section}
\counterwithin{table}{section}
\counterwithin{figure}{section}

\newcommand*{\QEDB}{\hfill\ensuremath{\square}}

\comment{
\usepackage{fancyhdr}
\pagestyle{fancy}
\fancyhf{}
\rhead{Dissertation}
\lhead{}
\rfoot{Page \thepage}
}

\makeatletter
\newcommand*\bigcdot{\mathpalette\bigcdot@{.5}}
\newcommand*\bigcdot@[2]{\mathbin{\vcenter{\hbox{\scalebox{#2}{$\m@th#1\bullet$}}}}}
\makeatother

\usepackage{hyperref}
\hypersetup{
    colorlinks=true,
    citecolor=blue,   
    linkcolor=red,    
    urlcolor=blue     
}
\newcommand{\mcE}{\mathcal{E}}

\newcommand{\mcH}{\mathcal{H}}
\newcommand{\mcI}{\mathcal{I}}

\newcommand{\mcN}{\mathcal{N}}

\newcommand{\mcP}{\mathcal{P}}
\newcommand{\mcR}{\mathcal{R}}

\newcommand{\mcX}{\mathcal{X}}
\newcommand{\mcY}{\mathcal{Y}}
\newcommand{\mcZ}{\mathcal{Z}}

\newcommand{\mbE}{\mathbb{E}}

\newcommand{\mbN}{\mathbb{N}}

\newcommand{\mbR}{\mathbb{R}}
\newcommand{\mbV}{\mathbb{V}}

\newcommand{\ljn}{\lambda_{n,j}}
\newcommand{\lln}{\lambda_{n,\ell}}

\newcommand{\tvp}{\tilde{\varphi}}

\newcommand{\tplus}{(a_n I + T)^{-1}}
\newcommand{\intu}{\int_{[0,1]}}
\newcommand{\lt}{L^2([0,1])}

\newcommand{\vpha}{\hat{\varphi}_{a_n}}
\newcommand{\vpa}{\varphi_{a}}
\newcommand{\vpj}{\varphi_{J}}
\newcommand{\vphj}{\hat{\varphi}_{J_n}}

\newcommand{\ve}{\varepsilon}
\newcommand{\vp}{\varphi}

\newcommand{\sumin}{\sum_{i=1}^n}
\newcommand{\sumjJ}{\sum_{j=1}^J}
\newcommand{\sumjJn}{\sum_{j=1}^{J_n}}
\newcommand{\sumjinf}{\sum_{j=1}^{\infty}}
\newcommand{\sumkinf}{\sum_{k=1}^{\infty}}

\newcommand{\la}{\langle}
\newcommand{\ra}{\rangle}

\DeclarePairedDelimiter\floor{\lfloor}{\rfloor}

\usepackage{xcolor}

\usepackage[normalem]{ulem}
\definecolor{revpurple}{RGB}{128,0,160}
\newif\ifrevclean \revcleanfalse

\DeclareRobustCommand{\revdel}[1]{\ifrevclean\ifhmode\unskip\fi\else\sout{#1}\fi}
\DeclareRobustCommand{\revnote}[1]{\ifrevclean\ifhmode\unskip\fi\else{\small\color{revpurple}\hypersetup{linkcolor=revpurple,citecolor=revpurple}[\textbf{Comment:} #1]}\fi}
\DeclareRobustCommand{\revwhy}[1]{\ifrevclean\ifhmode\unskip\fi\else{\small\color{revpurple}\hypersetup{linkcolor=revpurple,citecolor=revpurple}[\textbf{Why this edit:} #1]}\fi}

\title{\huge{Weak Identification in Nonparametric Instrumental Variables Models}}
\vspace{6mm}
\author{\Large{Sukjin Han}\thanks{School of Economics, University of Bristol, UK. \protect\\
Emails: sukjin.han@gmail.com, stuart.lane@bristol.ac.uk, senay.sokullu@bristol.ac.uk} \hspace{10mm} \Large{Stuart Lane}\footnotemark[1] \hspace{10mm} \Large{Senay Sokullu}\footnotemark[1] \\ \\}
\begin{document}

\maketitle

\begin{abstract}
\noindent We characterize weak instruments in nonparametric instrumental variables (NPIV) models as a drifting sequence of operators with local-to-zero eigenvalues, and show the difference between this and the ill-posed inverse problem. Using this sequence, we derive the convergence rate of the Tikhonov-regularized and truncated series estimators. Importantly, we show that the truncated estimator attains the minimax optimal convergence rate over a class of distributions, and the Tikhonov estimator attains the rate only when unsaturated. When eigenvalues share the localization factor $n^{-2\delta}$, both estimators are consistent for each fixed $\delta<1/2$. At $\delta = 1/2$, no estimator is uniformly consistent over the class of distributions considered. Convergence rates depend jointly on the smoothness of the structural function, the speed of polynomial decay of the eigenvalues, and the instrument localization rate. Theoretical results are supported by exact MISE calculations and a Monte Carlo exercise.

\vspace{0.2in}


\end{abstract}

\newpage

\clearpage

\vspace{3mm}

\section{Introduction}\label{sec intro}

In nonparametric instrumental variables (NPIV) models, the structural function of interest $\vp$ satisfies the conditional moment restriction
\begin{align}\label{eq conditional moment restriction}
    \mbE[Y - \vp(X)|Z] = 0 \,\,\, a.s.,
\end{align}
where $Y$ is the outcome of interest, $X$ is an endogenous regressor, and $Z$ is an instrument \citep{newey2003instrumental, hall2005nonparametric, darolles2011nonparametric}. Nonparametric IV methods have been used to study many topics such as Engel curves \citep[e.g.,][]{blundell2007semi}, demand for differentiated products \citep[e.g.,][]{compiani2022market}, and international trade flows \citep[e.g.,][]{adao2020heterogeneous}. Weak instruments are also well documented in nonlinear models, notably in the estimation of demand for differentiated products, where instruments based on product characteristics can have little power \citep{reynaert2014improving, armstrong2016large, gandhi2019measuring}, in the Engel-curve estimation \citep{blundell2007semi}, and in the estimation of Euler equations \citep{stock2000gmm}; see \citet{andrews2019weak} for a recent survey of weak IV. Even under standard identification conditions, estimation of $\vp$ in \eqref{eq conditional moment restriction} is an ill-posed inverse problem, as this requires inverting a linear operator $T$ whose eigenvalues $\lambda_j$ have limit point zero as $j \to \infty$. Optimal convergence rates are therefore slower than standard nonparametric convergence rates for functions of comparable smoothness \citep{stone1982optimal, chen2011rate}. In linear IV models, a weak relationship between the instrument and endogenous regressor is known to cause standard asymptotics to be a poor approximation of estimator behavior \citep{bound1995problems, staiger1997}. This is also a concern in NPIV models, but this second possible source of estimation difficulty has yet to receive much attention, despite the fact that estimation is considerably more challenging in these models than in linear models.

As a foundation for the weak-instrument framework, we start with the simple case where the instrument is irrelevant. When $X$ and $Z$ are independent, the operator collapses to rank one, and therefore has a unique positive eigenvalue, with eigenfunction proportional to the density of $X$. Only the level $\mbE[\vp(X)]$ remains identified. We then characterize weak instruments using a drifting sequence of operators $T_n$, which for each finite $n$, is associated with a sequence of eigenvalues $\ljn \asymp n^{-2\delta}\lambda_j$ for $j \geq 2$, in the spirit of \citet{staiger1997}. Instrument weakness comes from the decay of $\ljn$ in $n$, with standard ill-posedness coming from the decay of $\ljn$ in $j$. The parameter $\delta$ gives the instrument localization rate. 

Based on this framework, as the first main contribution of the paper, we derive convergence rates for the truncated and Tikhonov-regularized series estimators, which are jointly dependent on the degree of ill-posedness (indexed by a parameter $\alpha$), the smoothness of $\vp$ (indexed by parameter $\beta$), and the instrument weakness parameter $\delta$. Then, as the second main contribution of the paper, we derive the minimax rate over a class of distributions $\mcP(\alpha, \beta, \delta)$. We establish that the truncated estimator attains this rate for all $\delta < 1/2$, whereas the Tikhonov estimator attains this bound only when it is unsaturated. In the saturated case, we show that the Tikhonov estimator does not attain this rate for any deterministic choice of the regularization parameter when $\delta<1/2$. When $\delta=0$, the minimax rate coincides with the rate derived by \citet{hall2005nonparametric} (but under their respective conditions). At $\delta = 1/2$, no estimator is uniformly consistent over the class of distributions considered; this boundary aligns with other results in the literature \citep{staiger1997, dufour1997some, hahn2002discontinuities}, and we establish that it continues to hold in the NPIV setting despite the additional difficulty posed by ill-posedness. Exact mean integrated squared error (MISE) calculations and a Monte Carlo exercise illustrate the finite-sample behavior of the two estimators.

Our work builds on results on identification and estimation in NPIV models \citep{ai2003efficient, newey2003instrumental, hall2005nonparametric, blundell2007semi, chen2009efficient, darolles2011nonparametric, chen2011rate, johannes2011convergence, horowitz2011applied, chen2012estimation, chen2015sieve}. \citet{hall2005nonparametric}, \citet{darolles2011nonparametric} and \citet{gagliardini2012tikhonov} propose regularized estimators and provide convergence rates, and \citet{hall2005nonparametric} and \citet{chen2011rate} derive minimax rate results for NPIV models. Under sup-norm loss, \citet{chen2018optimal} give optimal rates for the structural function and its derivatives, and \citet{chen2025adaptive} develop adaptive estimators and uniform confidence bands. \citet{d2011completeness} and \citet{andrews2017examples} give sufficient conditions for the completeness condition, the standard identification condition in NPIV models \citep{newey2003instrumental, darolles2011nonparametric}, which is a nonparametric analogue of the rank condition in linear IV. \citet{freyberger2017completeness} develops a test that can be used to bound the diameter of the identified set and the asymptotic bias of an NPIV estimator. \citet{babii2025completeness} provide convergence rates for the identified component of $\vp$ when the completeness condition fails. \citet{han2020nonparametric} characterizes weak identification as concurvity in nonparametric triangular models using a drifting sequence of reduced-form functions, and proposes a regularization method to mitigate it. We study how ill-posedness interacts with instrument weakness in NPIV models and derive minimax rates for estimating the structural function over a class of sequences that approach instrument irrelevance, but where completeness holds at every fixed sample size. \citet{kaji2021theory} develops a general theory of weak identification in semiparametric models by characterizing weakly regular parameters through locally homogeneous mappings of degree zero, and explains why weak identification makes consistent estimation impossible under root-$n$ localization. Our paper characterizes how the convergence rate of NPIV estimators deteriorates as instruments approach the weak identification boundary and establishes the minimax optimal rate of convergence.

The paper is organized as follows. Section \ref{sec livweak} reviews weak instruments in linear IV models using the operator notation of NPIV models. Section \ref{sec model} introduces the NPIV model under strong identification. Section \ref{sec irrelevant} relaxes strong identification, and characterizes the operator when the instrument is irrelevant. Section \ref{sec weakiv} introduces weak instruments via the properties of the eigenvalues of a drifting sequence of operators, and we derive convergence rates and also establish minimax optimality. Section \ref{sec numerical} presents exact MISE calculations, and Section \ref{sec conclusion} concludes. To focus on the essence of the problem, we conduct the main analysis treating the operator as known. Section \ref{sec extension} extends the analysis to the case of an unknown operator. All proofs are deferred to Appendix \ref{sec proofs}, and an additional Monte Carlo validation exercise is presented in Appendix \ref{sec validation}.

\section{Linear model with weak instruments}\label{sec livweak}

To gain some intuition for our approach to developing a weakly identified NPIV model, it is useful to review the linear IV model, but using finite-dimensional operators and the eigenvalue decomposition. This is an adaptation of the results given for ridge regression in Section 5.1 of \citet{carrasco2007linear} that links known linear results with the notation used for the NPIV results in \citet{hall2005nonparametric}. The baseline linear IV model is
\begin{align*}
    Y = X\beta + U, \,\,\,
    X = Z\Pi + V, \,\,\, \mbE[U|X] \neq 0,
\end{align*}
where $Y\in\mbR^n$ is the dependent variable, $X\in\mbR^{n\times K}$ is the matrix of endogenous regressors, $Z\in\mbR^{n\times L}$ is the matrix of valid instruments such that $\mbE[U|Z] = 0$, $\beta\in\mbR^{K}$ is the vector of coefficients of interest, $\Pi\in\mbR^{L\times K}$ is the first-stage parameter matrix, and $(U, V)\in\mbR^{n\times(K+1)}$ are the errors, with $L\geq K$. Define the positive-semidefinite self-adjoint operator $T:\mbR^K\to\mbR^K$ as 
\begin{align}\label{eq 2slstbrtheta}
    Tb = \mbE[X'Z/n]\mbE[Z'Z/n]^{-1}\mbE[Z'X/n]b = \Pi'\mbE[Z'Z/n]\Pi b
\end{align}
for any $b\in\mbR^K$, since $\mbE[Z'V/n]= 0$. Because $T$ is finite-dimensional, it is a $K\times K$ matrix. It admits an eigenvalue decomposition in terms of an orthogonal matrix $\Phi\in\mbR^{K\times K}$ and a diagonal matrix $\Lambda \in \mbR^{K\times K}$. The matrix $\Phi$ has $j$-th column $\phi_j$, where $\{\phi_j\}_{j=1}^K$ forms an orthonormal basis for $\mbR^K$. Let $\lambda_j$ denote the $j$-th diagonal element of $\Lambda$. Then,
\begin{equation*}
    T = \Phi\Lambda \Phi' = \sum_{j=1}^K \lambda_j\phi_j\phi_j', \,\,\,
    Tb = \Phi\Lambda \Phi'b = \sum_{j=1}^K \lambda_j\la b,\phi_j\ra\phi_j,
\end{equation*}
for any $b\in\mbR^K$, and with $\Phi' = \Phi^{-1}$. Then,
\begin{equation}\label{eq 2sls tbr}
    T\beta = r,
\end{equation}
where $r\in\mbR^K$ is defined as $r=\mbE[X'Z/n]\mbE[Z'Z/n]^{-1}\mbE[Z'Y/n]$. As $T$ is positive-semidefinite, its eigenvalues satisfy $\lambda_j \geq 0$. The standard identification condition, in conjunction with instrument exogeneity, is $\textup{rank}(\Pi)=K$ (the rank condition), and given this, all eigenvalues are strictly positive. Then, $\beta$ is identified by the simple inversion $\beta = T^{-1}r$. Assuming for ease of exposition that $Z$ is fixed and $\Pi$ is known, the oracle 2SLS estimator $\hat{\beta}$ that solves \eqref{eq 2sls tbr} is
\begin{equation*}
    \hat{\beta} = \hat{T}^{-1}\hat{r} = (\Pi'Z'Z\Pi)^{-1}\Pi'Z'Y.
\end{equation*}
Let $Q_n = Z'Z/n$, and assume that $Q_n \to Q$, where $Q$ is positive-definite. Together with $\textup{rank}(\Pi)=K$, this implies that $\Pi'Q\Pi$ is positive-definite. Assuming $\mbE[\ve|Z]=0$ and $\mbV(\ve | Z)=\sigma_{\ve}^2I_n$, for $\ve=U+V\beta$, the conditional mean-squared error (MSE) of
$\hat{\beta}$ is
\begin{align*}
    \mbE \left[\|\hat{\beta}-\beta\|^2|Z\right] = \frac{\sigma_\ve^2}{n} \textup{tr}\left[(\Pi'Q_n\Pi)^{-1}\right].
\end{align*}
Therefore, denoting the eigenvalues of $\Pi'Q\Pi$ by
$\{\lambda_j\}_{j=1}^K$,
\begin{align}\label{eq 2slsnorm}
    \mbE\!\left[\|\hat{\beta}-\beta\|^2\mid Z\right] = \frac{\sigma_\ve^2}{n} \sum_{j=1}^K\frac{1}{\lambda_j} +o(n^{-1}).
\end{align}
Since $Q$ is positive-definite and $\textup{rank}(\Pi)=K$, all eigenvalues of $\Pi'Q\Pi$ are strictly positive, and hence the MSE converges to zero at rate $n^{-1}$. 

To incorporate weak instruments, assume that the first-stage parameter is local-to-zero, such that $\Pi = \Pi_n = Cn^{-\delta}$ for some constant matrix $C\in\mbR^{L\times K}$ and $\delta \in \mbR_+$. Therefore $\lim_{n\to\infty}\Pi_n = 0$ for any $\delta>0$ and standard strong-instrument asymptotics are valid if $\delta=0$. But this implies that the operator $T$, which is dependent on $\Pi_n$, also becomes a drifting sequence denoted $\{T_n\}_{n\in\mbN}$ such that $T_n\to T_0$. This also implies that $\ljn = O(n^{-2\delta})$, since
\begin{equation*}
    T_n b = \mbE[X'Z/n]\mbE[Z'Z/n]^{-1}\mbE[Z'X/n]b = n^{-2\delta} C'\mbE[Z'Z/n]C b.
\end{equation*}
For the weak-instrument sequence $\Pi_n=Cn^{-\delta}$, assume that $C'QC$ is positive-definite and denote its eigenvalues by $\{\lambda_j\}_{j=1}^K$. Since $Q_n\to Q$,
\begin{align}\label{eq 2slsmsess}
    \mbE\left[\|\hat{\beta}-\beta\|^2 | Z\right] = \sigma_\ve^2 n^{-(1-2\delta)} \textup{tr}\left[(C'Q_nC)^{-1}\right]= n^{-(1-2\delta)}\sigma_\ve^2 \sum_{j=1}^K\frac{1}{\lambda_j} +o\left(n^{-(1-2\delta)}\right).
\end{align}
From inspection of \eqref{eq 2slsmsess}, the MSE of the oracle 2SLS converges to zero whenever $\delta<1/2$. Asymptotic normality is also achieved under the usual regularity conditions, but this comes at rate $n^{1/2 - \delta}$ rather than the usual parametric rate of $n^{1/2}$. The rate of localization of the matrix $\Pi_n$ plays a fundamental role in the properties of the oracle 2SLS under weak identification.

\section{Nonparametric model with strong instruments}\label{sec model}

For ease of exposition, consider the model under standard identification conditions before introducing the weak-instrument framework. The baseline model is
\begin{equation}\label{eq mainmodel}
    Y = \vp(X) + U,
\end{equation}
where $Y\in\mcY \subseteq \mbR$ is the outcome variable, $X\in \mcX$ is the endogenous regressor, $\vp: \mcX \to \mbR$ is the unknown structural function of interest, $U \in \mbR$ is the error term, and let $Z \in \mcZ$ be an instrument. Both $X$ and $Z$ are scalar continuous random variables.

\begin{assum}\label{as iid}
$\{(Y_i,X_i,Z_i)\}_{i=1}^n$ is an i.i.d. sample of $(Y,X,Z)$, where $\mcX, \mcZ \subseteq [0,1]$. Draws $Y_i$, $X_i$ and $Z_i$ are all scalar for each $i\in\{1,...,n\}$.
\end{assum}

\begin{assum}\label{as correctspec}
The instrument is valid, so $\mbE[Y - \vp(X) | Z = z] = 0$ $a.s.$
\end{assum}

\begin{assum}\label{as jointpdf}
The joint distribution of $(X,Z)$ has density $f_{XZ}(x,z):\mcX\times \mcZ\to \mbR_{++}$, and there exist  constants $0 < C_{XZ},C_X,C_Z < \infty$ such that $0<f_{XZ}(x,z)< C_{XZ}$ $\forall (x,z)\in \mcX \times \mcZ$, with the bounded marginals $f_{X}(x)$ and $f_Z(z)$ such that $0<f_{X}(x)< C_X$ $\forall x\in\mcX$ and $0<f_Z(z)< C_Z$ $\forall z\in\mcZ$. Further, there exists some constant $0 < C_Y < \infty$ such that $\mbE[Y^2],\mbE[Y^2|Z=z]< C_Y$.
\end{assum}

\noindent An i.i.d. sample and the support of $X$ and $Z$ being contained in the unit interval are standard NPIV assumptions \citep[e.g.,][]{hall2005nonparametric, darolles2011nonparametric}. Correct specification is maintained throughout with Assumption \ref{as correctspec}. Assumption \ref{as jointpdf} gives standard technical conditions, with the densities $f_{XZ}$, $f_X$ and $f_Z$ being strictly positive and bounded over their respective domains, where both the conditional and unconditional distributions of $Y$ are assumed to have finite variances.

We assume $\vp\in \lt$, the space of square integrable functions over $[0,1]$, with inner product and norm
\begin{equation}\label{eq ipandnormdef}
    \la h,g \ra_{\lt} = \intu h(x)g(x)dx, \,\,\, \norm{h}_{\lt}  = \left( \intu |h(x)|^2dx\right)^{1/2} 
\end{equation}
respectively (although from here, we suppress the $\lt$ subscript for convenience). Let $\{\phi_j\}_{j\in\mbN}$ be an orthonormal basis in $\lt$. Then, for any function $h\in\lt$,
\begin{equation}\label{eq hx}
    h= \sumjinf \la h,\phi_j\ra\phi_j =  \sumjinf  h_j\phi_j,
\end{equation}
where coefficients $\{h_j\}_{j \in \mbN}$ are the \textit{generalized Fourier coefficients} w.r.t. the basis $\{\phi_j\}_{j\in\mbN}$, and are dependent on both $h$ and $\{\phi_j\}_{j\in\mbN}$. 

Using the conditional moment restriction $\mbE[Y - \vp(X)|Z] = 0$ $a.s.$ from Assumption \ref{as correctspec}, we can express the NPIV model by the operator equation
\begin{equation}\label{eq opeq}
    (T\vp)(w) = r(w),
\end{equation}
where $T:\lt\to \lt$ is defined by
\begin{align}\label{eq thwdef}
    (Th)(w) = \intu\intu h(x) f_{XZ}(x,z)f_{XZ}(w,z)dz dx
\end{align}
for any $h\in\lt$ and $w\in[0,1]$, and
\begin{equation*}
    r(w) = \intu \mbE[Y|Z=z]f_{XZ}(w,z)f_Z(z)dz.
\end{equation*}
Equation \eqref{eq opeq} links the NPIV model to \eqref{eq 2sls tbr} in the linear model. Further, define $\tau(x,w) = \int_0^1 f_{XZ}(x,z)f_{XZ}(w,z)dz$, such that \eqref{eq thwdef} can be written as $(Th)(w) = \int_0^1 h(x) \tau(x,w)dx$. Therefore, $\tau(x,w)$ is the kernel of $T$. As $f_{XZ}$ is bounded, $\int_0^1\int_0^1 |\tau(x,w)|^2dxdw <\infty$, so $T$ is a Hilbert-Schmidt operator \citep[e.g.,][]{kress2013linear}. $T$ is also positive-semidefinite, as for any $h \in \lt$,
\begin{align*}
    \la h, Th \ra = \intu \left(\intu h(x)f_{XZ}(x,z)dx \right)^2 dz \geq 0.
\end{align*}

\begin{assum}\label{as injectivity}
The operator $T : \lt \to \lt$ is injective.
\end{assum}
Assumption \ref{as injectivity} is a nonparametric analogue of the rank condition from linear IV, and ensures a unique solution to the conditional moment restriction.

\begin{defi}[Singular system]\label{as singsyst}
Let $K:\mcH\to\mcE$ be a compact linear operator, where $\mcH$ and $\mcE$ are Hilbert spaces. Then, for the nonzero singular values of $K$, there exist a finite or countable index set $\mcI$, constants $\{\mu_j\}_{j\in\mcI}\subset\mbR_{++}$, and orthonormal systems $\{\phi_j\}_{j\in\mcI}\subset\mcH$ and $\{\psi_j\}_{j\in\mcI}\subset\mcE$ such that
\begin{equation}\label{eq thsvd}
    Kh = \sum_{j\in\mcI} \mu_j \la h,\phi_j\ra\psi_j
\end{equation}
for any $h\in\mcH$. The functions $\{\phi_j\}_{j\in\mathcal{I}}$ form an orthonormal basis for $\mcN(K)^\perp$, while $\{\psi_j\}_{j\in\mcI}$ form an orthonormal basis for $\overline{\mcR(K)}$. The collection $\{\mu_j,\phi_j,\psi_j\}_{j\in\mcI}$ is called a singular system for $K$.
\end{defi}

\noindent Hilbert-Schmidt operators are compact and linear, so $T$ admits a singular system. Specifically, $\{\lambda_j\}_{j\in\mbN}$ are the singular values of $T$, and $\{\phi_j\}_{j\in\mbN}$ and $\{\psi_j\}_{j\in\mbN}$ are the singular functions of $T$ and $T^*$ respectively, where $T^*:\lt\to\lt$ is the adjoint operator of $T$. As $T$ is positive-semidefinite, compact, and self-adjoint, this means that $\{\lambda_j\}_{j\in\mbN}$ are also the eigenvalues of $T^*$, and $\{\phi_j\}_{j\in\mbN}$ are the eigenfunctions of $T^*$ as well, as $T$ is its own adjoint. The following conditions hold:

    (a) eigenvalues $\{\lambda_j\}_{j\in\mbN}$ of $T$ satisfy $\lambda_1 \geq \lambda_2 \geq ... > 0$ with $\lim_{j\to\infty}\lambda_j = 0$,
    
    (b) eigenfunctions $\{\phi_j\}_{j\in\mbN}$ of $T$ form an orthonormal basis for $\lt$,
    
    (c) $T\phi_j = \lambda_j\phi_j$ for all $j\in\mbN$.

\noindent Part (a) states that the eigenvalues are ordered in terms of magnitude, with zero a limit point of the sequence $\{\lambda_j\}_{j\in\mbN}$. With both the monotonicity and limit constraints on the eigenvalues, then for any $\varepsilon > 0$, $\lambda_j<\varepsilon$ for infinitely many $j$. Part (b) follows from injectivity of $T$, and so any function $h\in\lt$ can be written as a linear combination of the functions $\{\phi_j\}_{j\in\mbN}$, as in \eqref{eq hx}. Part (c) gives the characteristic equation for $T$, relating the operator to the singular system.

Equation \eqref{eq opeq} is a \textit{Fredholm integral equation of the first kind}, a class of integral equations well known to be \textit{ill-posed} \citep{kress2013linear}. This follows as a standard inversion leads to a solution that is discontinuous in the data. Since the eigenvalues of $T^{-1}$ are $1/\lambda_j$, an inversion of $(T\vp)(w)=r(w)$ using $T^{-1}h = \sumjinf\lambda_j^{-1}\la h,\phi_j\ra\phi_j$ from \eqref{eq thsvd} yields the solution 
\begin{equation}\label{eq picard}
    \vp = T^{-1}r = \sumjinf\frac{\la r,\phi_j\ra}{\lambda_j}\phi_j = \sumjinf\vp_j\phi_j.
\end{equation}
By the Picard Theorem \citep{kress2013linear}, \eqref{eq picard} is the unique solution to \eqref{eq opeq}, and thus \eqref{eq picard} identifies $\vp$ in \eqref{eq mainmodel}.

\begin{assum}\label{as tknown}
The joint density $f_{XZ}(x,z)$ and the operator $T$ are known.
\end{assum}
Assumption \ref{as tknown} has precedent within the NPIV theory literature e.g. \citet{florens2011identification} assume $T$ is known to study the effects of a noninjective $T$ arising from failure of the completeness condition. As ill-posedness is present in this model, removing possible effects from operator-estimation error more clearly elucidates the relationship between ill-posedness and identification failure. We extend our analysis to the case of unknown $T$ in Appendix \ref{sec extension}.

Given Assumption \ref{as tknown}, a naive approach to estimating $\vp$ would therefore be to invert $T$ and estimate $r$ using some simple estimator $\hat{r}$ to form
\begin{equation*}
    \hat{\vp}_{naive} = T^{-1}\hat{r} = \sumjinf\frac{\la \hat{r},\phi_j\ra}{\lambda_j}\phi_j.
\end{equation*}
Consistency of $\hat{r}$ alone does not guarantee that $T^{-1}\hat{r}$ is consistent for $\vp$. As the eigenvalues satisfy $1/\lambda_j\to\infty$ as $j\to\infty$, $T^{-1}$ is discontinuous \citep{horowitz2009semiparametric}.

Due to the ill-posed nature of the problem, some form of regularization is required. Two common forms of regularized solution to \eqref{eq opeq} are the Tikhonov-regularized and the series-truncated solutions \citep{engl1996regularization}, defined using regularization parameters $a$ and $J$. The Tikhonov-regularized solution $\vpa$ and the series-truncated solution $\vpj$ are defined as
\begin{equation}\label{eq galpha}
    \vpa = (aI + T)^{-1} r = \sumjinf\frac{\la r,\phi_j\ra}{(a+\lambda_j)}\phi_j, \,\,\, \vpj = \sum_{j=1}^{J}\frac{\la r,\phi_j\ra}{\lambda_j}\phi_j,
\end{equation}
respectively.\footnote{We refer to these as the Tikhonov and truncated solutions respectively for the remainder of this paper.} Both of these are well-defined regularized solutions. Regularization works due to the effect both schemes have on the eigenvalues of the regularized version of $T$; the naive solution uses $T^{-1}$ with eigenvalues $\{1/\lambda_j\}_{j\in\mbN}\,$, whereas the Tikhonov solution uses $(aI + T)^{-1}$ with eigenvalues $\{1/(a+\lambda_j)\}_{j\in\mbN}$ and the series truncation solution uses an inverse operator with eigenvalue sequence $\{(1/\lambda_j)\cdot 1(j\leq J)\}_{j\in\mbN}$, with $1(\cdot)$ denoting the indicator function. Then, the inverse eigenvalues do not diverge as $j\to\infty$ but rather are bounded above by either $a^{-1} < \infty$ or $\lambda_{J}^{-1} < \infty$. Both schemes produce regularized solutions that are continuous in $\hat{r}$, although at the cost of regularization bias. Constructing consistent plug-in estimators of the regularized solutions is then easy, although these estimators will converge to the regularized solutions $\vp_a$ and $\vp_J$ rather than the true solution $\vp$. Therefore, we require $a_n \to 0$ and $J_n \to \infty$ as $n\to\infty$ such that $\norm{\vp_{a_n}-\vp}^2=o(1)$ and $\norm{\vp_{J_n}-\vp}^2=o(1)$.\footnote{For notational convenience, we suppress subscript $n$ and write $\vp_{a}$ and $\vp_{J}$ for the remainder of the paper.} Given appropriate regularity conditions on the rates of $a_n$ and $J_n$, consistent estimators of $\vp$ are then available using
\begin{equation}\label{eq rhat}
    \hat{r}(w) = \frac{1}{n}\sumin Y_i f_{XZ}(w,Z_i).
\end{equation}
The Tikhonov-regularized and truncated series estimators are then
\begin{align}\label{eq galphaest}
    \vpha &= \tplus \hat{r} = \sumjinf\frac{\la \hat{r},\phi_j\ra}{(a_n+\lambda_j)}\phi_j, \\ 
    \vphj &= \sum_{j=1}^{J_n}\frac{\la \hat{r},\phi_j\ra}{\lambda_j}\phi_j,
\end{align}
respectively. To derive the rates of convergence of both $\vpha$ and $\vphj$, the following assumption on the generalized Fourier coefficients of the structural function $\vp$ is required. 
\begin{assum}\label{as vpj}
There exists $\beta>1/2$ such that the generalized Fourier coefficients $\{\vp_j\}_{j \in\mbN}$ of $\vp$ with respect to the basis $\{\phi_j\}_{j\in\mbN}$ satisfy $|\vp_j| \leq C_{\vp}j^{-\beta}$ for some $0 < C_\vp < \infty$ and for every $j\in\mbN$.
\end{assum}
Assumption \ref{as vpj} states that the magnitudes of the generalized Fourier coefficients $\{\vp_j\}_{j \in\mbN}$ decay polynomially in $j$, with the rate of decay (and thus smoothness of $\vp$ w.r.t. the basis $\{\phi_j\}_{j\in\mbN}$, which are also the eigenfunctions of $T$) increasing in $\beta$. For the eigenvalue decay, assume $\lambda_j \asymp j^{-\alpha}$ for some constant $\alpha$ such that $\alpha+1/2>\beta$, where $p \asymp q$ if $p/q \to c \in (0, \infty)$; with this restriction, the Tikhonov and truncated estimators attain the same rate of convergence. Since the decay of the eigenvalues is polynomial, this setting is referred to as the \textit{mildly ill-posed} case (the severe case is where the eigenvalue decay is exponential). Given the assumptions listed in \citet{horowitz2009semiparametric} along with assuming that the regularization parameters satisfy $a_n \asymp n^{-\alpha/(2\beta+\alpha)}$ and $J_n \asymp n^{1/(2\beta+\alpha)}$ for $\vpha$ and $\vphj$ respectively, the convergence rates for the two estimators are given as
\begin{equation}\label{eq gharoc sia}
    \mbE\left[\norm{\vpha-\vp}^2\right] = O \left(n^{-(2\beta-1)/(2\beta+\alpha)} \right)
\end{equation}
and
\begin{equation}\label{eq ghjroc sia}
    \mbE\left[\norm{\vphj-\vp}^2\right] = O \left( n^{-(2\beta-1)/(2\beta+\alpha)} \right).
\end{equation}
Therefore, both estimators have the same rate of convergence, which increases in $\beta$ but decreases in $\alpha$. Theorem 4.4 of \citet{hall2005nonparametric} shows that the rates given in \eqref{eq gharoc sia} and \eqref{eq ghjroc sia} are the fastest convergence rates attainable uniformly over a class of distributions $\mcP(\alpha,\beta)$ for $(Y,X,Z)$, in the minimax sense, such that for any $P\in\mcP(\alpha,\beta)$ and estimator $\tilde{\vp}$,
\begin{equation}\label{eq hh minimax}
    \liminf_{n\to\infty} \inf_{\tilde{\vp}}\sup_{P\in\mcP(\alpha,\beta)}\, n^{(2\beta-1)/(2\beta+\alpha)}\, \mbE_P\left[\norm{\tilde{\vp}-\vp}^2\right]>0. 
\end{equation}

The condition $\alpha+1/2>\beta$ is related to the source condition in \citet{carrasco2007linear}. Define the $\gamma$-regularity space for $T$ as 
\begin{equation*}
    \Phi_{\gamma} = \left\{ h \in \mcN(T)^{\perp} \, : \, \sumjinf\frac{\la h,\phi_j\ra^2}{\lambda_j^{\gamma}}< \infty \right\}
\end{equation*}
where $\mcN(T)^{\perp}$ denotes the orthogonal complement of the null space $\mcN(T) = \{h\in \lt:Th = 0\}$ of $T$.\footnote{Note that the denominator here is $\lambda_j^\gamma$ rather than $\lambda_j^{2\gamma}$; this is because the definition of the operator is essentially a self-adjoint ``square'' of the operator used in \citet{carrasco2007linear}.} The supremum of the exponents $\gamma$ for which $\vp\in\Phi_\gamma$ increases as the structural function $\vp$ becomes smoother, and $\gamma_2 > \gamma_1$ implies $\Phi_{\gamma_2} \subset \Phi_{\gamma_1}$. This plays an important role in the rate of convergence of estimators, as this controls the speed at which regularization bias vanishes. For Tikhonov regularization and $\vp\in\Phi_\gamma$, the squared regularization bias is of order $O(a_n^{\min\{\gamma,2\}})$, where $2$ is the saturation exponent in this parameterization. In particular, when $\alpha+1/2<\beta$, we have $\vp\in\Phi_2$, and hence the squared regularization bias is of order $O(a_n^2)$. Therefore, when the condition $\alpha + 1/2 > \beta$ is not satisfied, Tikhonov regularization cannot take advantage of the increased smoothness of the structural function, as there is an upper bound on how quickly the regularization bias can vanish. This is known as Tikhonov saturation. This disadvantage is not present with series truncation (see \citet{carrasco2007linear}).\footnote{Given known $T$, the series-truncated regularized solution is equivalent to the spectral-cutoff regularized solution, defined as
\begin{equation*}
    \vp_a = \sum_{\lambda_j \geq h_n/c}\frac{1}{\lambda_j}\la r, \phi_j \ra \phi_j,
\end{equation*}  
for some threshold $h_n/c$, $h_n\to 0$ and $c$ constant. \citet{carrasco2007linear} prove that the regularization bias here is of order $O(a_n^\gamma)$, and so this regularization scheme does not have the same qualification limitation as Tikhonov.}

\section{Irrelevant instruments}\label{sec irrelevant}

We start by assuming independence of $X$ and $Z$, and this will serve as the foundation for the weak-instrument framework.
\begin{assum}\label{as irfxz}
The joint density satisfies $f_{XZ}(x,z)=f_X(x)f_Z(z)$ for every $(x,z)\in\mcX\times\mcZ$.
\end{assum}
Denoting the operator by $T_0$ with singular system $\{\lambda_{0,j},\phi_{0,j}\}_{j\in\mbN}$, then
\begin{equation*}
    (T_0 \vp)(w) = \norm{f_Z}^2f_X(w)\intu \vp(x)f_X(x)dx = \norm{f_Z}^2f_X(w)\,\mbE[\vp(X)].
\end{equation*}
This follows since the kernel $\tau_0(x,w)$ of $T_0$ simplifies to
\begin{align}\label{eq tauindep}
    \tau_0(x,w) = \intu f_X(x)f_X(w)f_Z(z)^2dz = \norm{f_Z}^2f_X(x)f_X(w),
\end{align}
where the second equality follows from \eqref{eq ipandnormdef}.\footnote{A similar result is considered in an early manuscript version of \citet{han2020nonparametric}, where it is explicitly assumed that the first-stage is additive and linear, and the first-stage parameter is set to zero (although the researcher does not know this relationship). Here, we make no assumptions on the form of the first-stage such as linearity or additivity.}

\begin{defi}[Degenerate integral operator]\label{def degint}
Let $K:\mcH\to \mcE$ be an integral operator with kernel $k(x,w)$. Then, $K$ is degenerate if for some $m\in\mbN$, the kernel satisfies 
\begin{equation*}
    k(x,w) = \sum_{j=1}^{m}\psi_{x,j}(x)\psi_{w,j}(w),
\end{equation*}
for functions $\psi_{x,j}\in\mcH$, $\psi_{w,j}\in\mcE$ for $j\in\{1,..,m\}$. The smallest such $m$ defines the order of $K$.
\end{defi}
Given Definition \ref{def degint}, $T_0$ is degenerate due to the form of $\tau_0(x,w)$. Following \citet{carrasco2007linear}, an $m$-th order degenerate integral operator will have at most $m$ nonzero eigenvalues, because $\textup{dim}(\mathcal{R}(K)) \leq m$ where $\mcR(K)$ is the range of $K$. In this specific case, the kernel $\tau_0(x,w)$ of $T_0$ satisfies Definition \ref{def degint} with $m=1$, as $\tau_0(x,w) = \psi_{x,1}(x)\psi_{w,1}(w)$, with $\psi_{x,1}(x) = \zeta\norm{f_Z}^{\theta}f_X(x)$ and $\psi_{w,1}(w) = \zeta^{-1}\norm{f_Z}^{2-\theta}f_X(w)$ for some constants $\theta\in\mbR$ and $\zeta\in\mbR\setminus\{0\}$ (with $\psi_{x,1}(x) = \norm{f_Z}f_X(x)$ and $\psi_{w,1}(w) = \norm{f_Z}f_X(w)$ for $\theta = \zeta = 1$). This means that $T_0$ has a unique positive eigenvalue.\footnote{$T_0$ could only have no positive eigenvalues in the trivial cases of $\norm{f_Z}^2=0$ or $f_X(w)=0$ for every $w\in[0,1]$. Both of these cases are ruled out by Assumption \ref{as jointpdf}.} We can characterize this unique positive eigenvalue and associated eigenfunction for $T_0$.

\begin{thm}\label{thm l1phi1}
Let Assumptions \ref{as iid}, \ref{as correctspec}, \ref{as jointpdf}, \ref{as tknown} and \ref{as irfxz} hold. Then, $T_0$ has a unique positive eigenvalue $\lambda_{0,1} = \norm{f_X}^2\norm{f_Z}^2$, with one-dimensional eigenspace $\textup{span}(f_X)$. Choosing the positive orientation gives $\phi_{0,1} = f_X/\norm{f_X}$.
\end{thm}
From Theorem \ref{thm l1phi1}, the eigenvalue $\lambda_{0,1}$ is the product of the squared norms of the marginals $f_X$ and $f_Z$. The zero eigenvalue has infinite multiplicity, since $\lambda_{0,j} = 0$ for every $j\geq 2$.

\section{Weak instruments}\label{sec weakiv}

We first consider a sequence of joint densities converging uniformly to $f_X f_Z$ to motivate the conditions on the eigenvalues of a sequence of operators $\{T_n\}_{n\in\mbN}$ that approaches $T_0$. Formally, we consider the following triangular array.
\begin{assum}\label{as triangular}
For each $n \in \mbN$, we observe an i.i.d. sample $\{(Y_{ni},X_{ni},Z_{ni})\}_{i=1}^n$  drawn from a distribution $P_n$, where the joint distribution of $(X_{ni},Z_{ni})$ has density $f_{XZ,n}$. Assumptions \ref{as correctspec} and \ref{as jointpdf} hold under $P_n$ for every $n$, with the constants $C_{XZ}$, $C_X$, $C_Z$, and $C_Y$ uniform in $n$. Also, there exists a constant $0 < C_\vp<\infty$ such that $| \vp_j| \leq C_\vp j^{-\beta}$ for every $j \in \mbN$, $\beta > 1/2$, uniformly in $n$.
\end{assum}
The standard strong-identification joint density can be written as
\begin{equation}\label{eq fxzdensity}
    f_{XZ}(x,z) = \sumjinf\sumkinf d_{jk}\phi_j(x)\phi_k(z), \,\,\, f_X(x) = \sumjinf b_j\phi_j(x), \,\,\, f_Z(z) = \sumkinf c_k\phi_k(z),
\end{equation}
for coefficient sequences $\{d_{jk}\}_{j,k\in\mbN}$, $\{b_j\}_{j\in\mbN}$, and $\{c_k\}_{k\in\mbN}$. Under independence, $f_{XZ}$ is the product of the marginals $f_X$ and $f_Z$. Since $\norm{f_{XZ} - f_X f_Z}_{\infty} =0$  when $X$ and $Z$ are independent by definition, where $\norm{h}_{\infty} = \sup_{x\in\mcX}|h(x)|$ is the sup norm, then \eqref{eq fxzdensity} gives $d_{jk}  = b_j c_k$ for every $j,k\in\mbN$. With weak instruments, there exists some drifting sequence of distributions such that independence holds asymptotically, with finite-sample dependence diminishing with $n$. Therefore, the joint and marginal densities become dependent on $n$ such that for fixed $n \in \mbN$,
\begin{equation}\label{eq fxzdensityn}
    f_{XZ,n}(x,z) = \sumjinf\sumkinf d_{n,jk}\phi_j(x)\phi_k(z), \,\,\, f_{X,n}(x) = \sumjinf b_{n,j}\phi_j(x), \,\,\, f_{Z,n}(z) = \sumkinf c_{n,k}\phi_k(z).
\end{equation}
For this illustration, suppose that the sequence $\{d_{n,jk}\}_{j,k\in\mbN}$ satisfies:

    (a) $d_{n,jk} \neq b_{n,j} c_{n,k}$ for at least some $j,k\in\mbN$ for every $n\in\mbN$, and
    
    (b) $b_{n,j} \to b_j$, $c_{n,k} \to c_k$, and $d_{n,jk} - b_j c_k \to 0$ for every $j,k\in\mbN$ as $n\to\infty$,
    
\noindent where $b_j$ and $c_k$ are the Fourier coefficients of the asymptotic marginals. In addition, the sequence of densities converges uniformly, such that
\begin{equation}\label{eq fxznminusfxfzn}
    \lim_{n\to\infty}\norm{f_{X,n} - f_X}_{\infty} = 0, \,\,\, \lim_{n\to\infty}\norm{f_{Z,n} - f_Z}_{\infty} = 0, \,\,\,\lim_{n\to\infty}\norm{f_{XZ,n} - f_X f_Z}_{\infty} = 0.
\end{equation}

\begin{exmpl}[Linear IV model]\label{ex normal}
Consider the linear model from Section \ref{sec livweak}. Suppose $K=L=1$ and suppose the first-stage regression is $X = ZC/\sqrt{n}+V$, where $Z,V\sim N(0,1)$ are independent and $C\neq 0$. Then, $X$ and $Z$ are bivariate normal with zero mean, $\mbV(Z) = 1$, $\mbV(X) = 1 + C^2/n$ and a correlation of $\rho_n = C/\sqrt{(n+C^2)}\in (-1,1)$. Then, $X$ and $Z$ are correlated for any finite $n$, but since $\rho_n\to 0$, asymptotically these variables are independent standard normals. Therefore,
\begin{equation*}
    \lim_{n\to\infty}\norm{f_{XZ,n} - f_X f_Z}_{\infty} = 0
\end{equation*}
and so $T_n$ is nonsingular for any finite $n$, but converges to the degenerate $T_0$ as $n\to\infty$ (as this is a scalar model, these operator properties simply imply that $T_n b = 0$ iff $b = 0$ for any finite $n\in\mbN$ and $T_0\, b = 0$ for any $b\in\mbR$). This follows from
\begin{equation*}
    T_n b = \frac{1}{n}\mbE[C'Z_iZ_i']\mbE[Z_iZ_i']^{-1}\mbE[Z_iZ_i'C]b = \frac{C^2}{n}b, \,\,\, T_0\, b = 0. 
\end{equation*}
\end{exmpl}
Example \ref{ex normal} shows how the weak instrument property of \eqref{eq fxznminusfxfzn} relates to the results from Section \ref{sec livweak} on the linear IV model. Under standard summability conditions that justify interchanging the infinite sums and integrals, for fixed $n \in \mbN$, the kernel $\tau_n(x,w)$ can be expressed as
\begin{equation}\label{eq taunfinite}
  \begin{split}
    \tau_n(x,w) &= \intu f_{XZ,n}(x,z)f_{XZ,n}(w,z)dz \\
    &=\sumjinf\sumkinf \sum_{p=1}^{\infty}\sum_{q=1}^{\infty} d_{n,jk}d_{n,pq}\phi_j(x)\phi_p(w)\intu\phi_k(z)\phi_q(z)dz \\
    &=\sumjinf\sumkinf \sum_{p=1}^{\infty} d_{n,jk}d_{n,pk}\phi_j(x)\phi_p(w),
  \end{split}
\end{equation}
where the second equality of \eqref{eq taunfinite} plugs \eqref{eq fxzdensityn} into the definition of $\tau_n(x,w)$. Then, Assumption \ref{as triangular} and \eqref{eq fxznminusfxfzn} imply that there exists some finite positive constant $C$ such that
\begin{align*}
    \sup_{x,w \in [0,1]} |\tau_n(x,w) - \tau_0(x,w)| \leq C \norm{f_{XZ,n} - f_X f_Z}_{\infty} \to 0.
\end{align*}
So, $\tau_n$ converges uniformly to $\tau_0$, as defined in \eqref{eq tauindep}. If the sequence of operators $\{T_n\}_{n \in \mbN}$ shares a fixed orthonormal basis $\{\phi_j\}_{j \in \mbN}$, the arbitrary $\ell$-th eigenvalue of $T_n$ for fixed $n \in \mbN$ solves the characteristic equation $(T_n\phi_{\ell})(w) = \lln \phi_{\ell}(w)$. Using \eqref{eq taunfinite}, the left-hand side can be written as
\begin{align*}
    (T_n\phi_{\ell})(w) = \intu \sumjinf\sumkinf\sum_{p=1}^{\infty} d_{n,jk}d_{n,pk}\phi_j(x)\phi_p(w)\phi_{\ell}(x)dx = \sum_{p=1}^{\infty}\sumkinf d_{n,\ell k} d_{n,pk}\phi_p(w).
\end{align*}
But, the characteristic equation implies 
\begin{equation}\label{eq conddjkdlk}
    \sumkinf d_{n,jk}d_{n,\ell k} = 
        \begin{cases} 
            \lambda_{n,\ell} \,\,\,\, \textup{ if $\ell = j$} \\
            0 \,\,\,\,\,\,\,\,\,\,\, \textup{ if $\ell \neq j$}
        \end{cases}.
\end{equation}
Condition \eqref{eq conddjkdlk} therefore places restrictions on the sum of the product of generalized Fourier coefficients rather than on each coefficient individually. 

\subsection{Estimator rates of convergence}

We now discuss the weak-instrument conditions for the sequence of drifting coefficients $\{d_{n,jk}\}_{j,k\in\mbN}$ of the joint densities $\{f_{XZ,n}\}_{n \in \mbN}$ and link them with the eigenvalues $\{\ljn\}_{n,j\in\mbN}$ of the operator sequence $\{T_n\}_{n \in \mbN}$, which in turn will allow us to derive convergence rates. We require three conditions on the eigenvalues $\{\ljn\}_{n,j\in\mbN}$ of $\{T_n\}_{n \in \mbN}$:

    (a) $\ljn \geq \lambda_{n,j+1} > 0$ for all $j \geq 2$ and for all $n\in\mbN$
    
    (b) $\lim_{j\to\infty} \ljn = 0$ for all $n\in\mbN$
    
    (c) $\lim_{n\to\infty} \lambda_{n,1}=\lambda_1>0$ and $\lim_{n\to\infty} \ljn = 0$ for all $j \geq 2$.
    
\noindent Parts (a) and (b) give conditions on the order of the eigenvalues $\{\ljn\}_{n,j\in\mbN}$ and on zero being a limit point of the sequence, which hold for every finite $n$. These generalize the usual conditions on the eigenvalues of $T$ from the strong-instrument case, as for fixed $n$, these conditions collapse to the usual eigenvalue conditions. Part (c) introduces weak instruments, with all eigenvalues except the first converging to zero as the sample size increases.

\begin{exmpl}[Linear IV model continued]\label{ex normal cont}
Consider the linear model from Section 2 and Example 5.2, but suppose that estimation is nonparametric. Standardize $X_n^* = X_n/\sqrt{1+C^2/n}$, so that $X_n^*$ and $Z$ are standard
normal with correlation $\rho_n = C/\sqrt{n+C^2}$. In the corresponding Gaussian $L^2$ spaces, the normalized Hermite polynomials form the singular functions of the conditional-expectation operator, whose singular values are $|\rho_n|^{j-1}$. Hence the associated normal operator has
eigenvalues
\begin{align*}
    \ljn=|\rho_n|^{2(j-1)},\,\, j\in\mathbb N.
\end{align*}
Thus, for every finite $n$, the eigenvalues decay exponentially in $j$, and the model is severely ill-posed. Moreover, $\lambda_{n,1}=1$, while $\ljn \to 0$ for every $j \geq 2$ as $n\to\infty$. This example is illustrative and uses Gaussian-weighted $L^2$ spaces rather than the $L^2([0,1])$ framework of the main results.
\end{exmpl}

The convergence rates below rely on the following conditions on the eigenvalues, and do not require the uniform convergence in \eqref{eq fxznminusfxfzn}.

\begin{assum}\label{as ljn}
The joint densities $\{f_{XZ,n}(x,z)\}_{n \in \mbN}$ and the operators $\{T_n\}_{n \in \mbN}$ are known, and the operators $T_n$ share a complete orthonormal eigenbasis $\{\phi_j\}_{j \in \mbN}$ of $\lt$. There exist constants $\alpha > 1$, $0 \leq \delta \leq 1/2$, and fixed finite constants $0 < c_{\lambda} \leq C_{\lambda} < \infty$ such that the eigenvalues $\{\ljn\}_{n,j\in\mbN}$ of $\{T_n\}_{n \in \mbN}$ satisfy:

    (a) $\lambda_{n,1} \to \lambda_1 >0$ as $n\to\infty$.
    
    (b) $\lambda_{n,1}\geq\lambda_{n,2}\geq \lambda_{n,3}\geq\cdots>0$ for every $n\in\mathbb N$.
    
    (c) $c_{\lambda} j^{-\alpha}n^{-2\delta} \leq\ljn \leq C_{\lambda} j^{-\alpha}n^{-2\delta}$ for every $j\geq 2$.
\end{assum}
Assumption \ref{as ljn} gives conditions on the eigenvalues $\{\ljn\}_{n,j\in\mbN}$ in the mildly ill-posed model introduced in Section \ref{sec model}. The rate of localization of the instruments is given by $\delta$; the larger the value of this constant, the faster the eigenvalues will converge toward zero as the sample size increases for $j\geq 2$. When $\delta=0$, each $\ljn$ stays bounded away from zero as $n\to\infty$. This is the strong-instrument benchmark, which is exempt from \eqref{eq fxznminusfxfzn} and from the convergence of $\ljn$ to zero for $j\geq2$ required above. This defines a sequence of operators $\{T_n\}_{n \in \mbN}$, and therefore also defines the sequence $\{r_n\}_{n\in \mbN}$ such that $r_n = T_n \vp$ and $r_{n,j} = \ljn \vp_j$ for each $n \in \mbN$. The empirical counterpart of $r_n$ for fixed $n$ is given by 
\begin{equation*}
    \hat{r}_n(w) = \frac{1}{n}\sumin Y_{ni} f_{XZ,n}(w,Z_{ni}),
\end{equation*}
and so the Tikhonov and truncated estimators become
\begin{equation*}
    \vpha = (a_nI + T_n)^{-1}\hat{r}_n = \sumjinf\frac{\la \hat{r}_n,\phi_j\ra}{(a_n+\ljn)}\phi_j, \,\,\, 
    \vphj = \sum_{j=1}^{J_n}\frac{\la \hat{r}_n,\phi_j\ra}{\ljn}\phi_j.
\end{equation*}
For notational simplicity, we suppress the first subscript on $Y_{ni}$, $X_{ni}$, and $Z_{ni}$. With this, we can derive the convergence rates of $\vpha$ and $\vphj$ under the weak-instrument sequence. We first consider the convergence rates assuming $\alpha + 1/2>\beta$.

\begin{thm}\label{thm main convergence rates}
Let Assumptions \ref{as vpj}, \ref{as triangular}, and \ref{as ljn} hold. Assume that $\alpha + 1/2>\beta$, and that $a_n \asymp n^{-(\alpha + 4\delta \beta)/(2\beta+\alpha)}$ and $J_n \asymp n^{(1-2\delta)/(2\beta+\alpha)}$. Then,
\begin{equation}\label{eq gharoc}
    \mbE\left[\norm{\vpha-\vp}^2\right] = O \left(n^{-(1-2\delta)[(2\beta-1)/(2\beta+\alpha)]} \right)
\end{equation}
and
\begin{equation}\label{eq ghjroc}
    \mbE\left[\norm{\vphj-\vp}^2\right] = O \left(n^{-(1-2\delta)[(2\beta-1)/(2\beta+\alpha)]} \right).
\end{equation}
\end{thm}
Theorem \ref{thm main convergence rates} gives the rate of convergence of the MISE of $\vpha$ and $\vphj$ as a polynomial of $n$ with exponent as a function of $(\alpha,\beta,\delta)$. Under these assumptions, both estimators attain the same rate of convergence. The convergence rates decrease in $\alpha$, increase in $\beta$, and decrease in $\delta$; all three have intuitive interpretations. Increasing $\beta$ smooths the structural function by increasing the rate at which the generalized Fourier coefficients of $\vp$ converge to 0, whereas increasing $\alpha$ increases the rate of eigenvalue decay, and therefore increases the degree of ill-posedness. Since $\delta$ captures the rate of localization, it is unsurprising that increasing this parameter weakens the instrument and thus leads to a slower convergence rate. Consistency is established with $\delta < 1/2$, but the derived rate becomes $O(1)$ at the $\delta = 1/2$ boundary, so Theorem \ref{thm main convergence rates} no longer establishes consistency.

A couple of interesting features about $\delta$ can be seen from Theorem \ref{thm main convergence rates}. Firstly, the limit as $\delta\to 0$ of the MISE convergence rate is the strong-instrument case where $\mbE[\norm{\vpha-\vp}^2] = O(n^{- (2\beta-1)/(2\beta+\alpha)})$ and $\mbE[\norm{\vphj-\vp}^2] = O(n^{- (2\beta-1)/(2\beta+\alpha)})$. Therefore, small deviations from the strong-instrument case will only lead to small decreases in the convergence rates of the estimators, and consistent estimation is still possible without significant convergence rate penalties. From \eqref{eq gharoc} and \eqref{eq ghjroc}, consistent estimation is possible whenever $\delta < 1/2$. In the linear IV model, the MSE of 2SLS is $O(n^{-(1-2\delta)})$ and consistency is achieved at rate $n^{1/2-\delta}$, which decreases with increasing $\delta$, but in the NPIV setting, the absolute effect on the convergence rate is dependent on $\alpha$ and $\beta$. In terms of the absolute reduction in the convergence rates, increasing $\alpha$ makes the reduction smaller, and increasing $\beta$ makes the reduction larger. A larger $\alpha$ implies a more ill-posed model, and therefore a lower initial absolute convergence rate that can be eroded by introducing additional instrument weakness. The interpretation is the opposite for $\beta$, where a larger $\beta$ ceteris paribus leads to improved convergence rates.

The above result only holds when $\alpha+1/2>\beta$, so consider the case $\alpha + 1/2 \leq \beta$. Although rates of convergence may not be optimal in this setting, this is still a setting of interest. We also derive the convergence rate of $\vpha$ and $\vphj$ under this alternative restriction.

\begin{thm}\label{thm saturated convergence rates}
Let Assumptions \ref{as vpj}, \ref{as triangular}, and \ref{as ljn} hold. Assume that $a_n \asymp n^{-(\alpha + 2\delta(2\alpha +1))/(3\alpha+1)}$ if $\beta > \alpha + 1/2$, $a_n \asymp n^{-[\alpha + 2\delta(2\alpha+1)]/(3\alpha+1)} \log (n)^{-\alpha/(3\alpha + 1)}$ if $\beta = \alpha + 1/2$, $0 \leq \delta < 1/2$ and $a_n \asymp n^{-1}$ if $\beta = \alpha + 1/2$, $\delta = 1/2$ and $J_n \asymp n^{(1-2\delta)/(2\beta+\alpha)}$ for any $\beta \geq \alpha + 1/2$. Then,
\begin{equation}\label{eq gharocslow}
    \mbE\left[\norm{\vpha-\vp}^2\right] = 
    \begin{cases}
        O \left(n^{-(1-2\delta)[2\alpha/(3\alpha+1)]} \right) &\textup{ if } \beta > \alpha+1/2 \\
        O \left(n^{-(1-2\delta)[2\alpha/(3\alpha+1)]}(\log (n))^{(\alpha+1)/(3\alpha +1)}\right) &\textup{ if } \beta = \alpha+1/2, \,\, 0 \leq \delta < 1/2, \\
        O (1) &\textup{ if } \beta = \alpha+1/2, \,\, \delta = 1/2
    \end{cases}
\end{equation}
and
\begin{equation}\label{eq ghjrocslow}
    \mbE\left[\norm{\vphj-\vp}^2\right] = O \left(n^{-(1-2\delta)[(2\beta-1)/(2\beta+\alpha)]} \right).
\end{equation}
\end{thm}
For $\delta<1/2$ and $\beta\geq\alpha+1/2$, the
worst-case MISE of $\vpha$ converges to zero more
slowly than that of $\vphj$. For $\delta<1/2$, the rates in \eqref{eq gharocslow} are also sharp, and cannot be improved by another deterministic choice of $a_n$; see Theorem \ref{thm tikhonov lower bound} below. The slower worst-case rate is therefore a property of the estimator, and not of the upper bound or the choice of $a_n$. In these models where $\beta$ is significantly larger than $\alpha$, Tikhonov-regularized estimators do not benefit from increasing the smoothness of $\vp$ in terms of rate of convergence. Intuitively, there is an upper bound on how quickly regularization bias can vanish with Tikhonov regularization that does not affect regularization via series truncation (see the discussion of the source condition in Section \ref{sec model}). This is well-documented in the NPIV literature \citep[e.g.,][]{carrasco2007linear, horowitz2009semiparametric, darolles2011nonparametric}. When $\beta = \alpha + 1/2$, the bias term for the Tikhonov estimator involves a harmonic sum, which produces the logarithmic factor in the convergence rate. Since the truncated estimator does not suffer from saturation effects, this could be seen as an advantage of the estimator over the Tikhonov estimator, e.g., consider $(\alpha,\beta) = (2,4)$ and $\delta = 0.1$. Then, the worst-case values of $\mbE[\norm{\vpha-\vp}^2]$ and $\mbE[\norm{\vphj-\vp}^2]$ decay approximately at the rates $n^{-0.46}$ and $n^{-0.56}$, respectively.

Define $g_{n,j}(z) = \int_0^1 \phi_j(w) f_{XZ,n}(w,z)dw$ and $\sigma_{n,j}^2 = \mbV(Yg_{n,j}(Z))$. Then, the exact MISEs of the Tikhonov and truncated estimators are given by
\begin{align*}
    MISE(a) = \frac{1}{n} \sumjinf \frac{\sigma_{n,j}^2}{(\ljn + a)^2} + \sumjinf \frac{a^2 \vp_j^2}{(\ljn + a)^2}, \,\,\,
    MISE(J) = \frac{1}{n} \sumjJ \frac{\sigma_{n,j}^2}{\ljn^2} + \sum_{j=J+1}^{\infty} \vp_j^2,
\end{align*}
respectively, where these expressions are derived in the proof of Theorem \ref{thm main convergence rates}.

\subsection{Minimax optimality}

For $\alpha > 1$, $\beta > 1/2$, and $0 \leq \delta \leq 1/2$, denote by $\mcP(\alpha,\beta,\delta)$ the class of triangular array data-generating processes $P = \{P_n\}_{n \in \mbN}$ that satisfy Assumptions \ref{as triangular} and \ref{as ljn}, where the constants $C_Y$, $C_X$, $C_Z$, $C_{XZ}$, $c_{\lambda}$, $C_{\lambda}$ are fixed and uniform over the class. If necessary, select $c_{\lambda}$ sufficiently small and $C_X$, $C_Z$, and $C_{XZ}$ sufficiently large such that
\begin{align*}
    2c_{\lambda}\sum_{j=2}^{\infty} j^{-\alpha} < 1, \,\,\, C_X,C_Z > 1, \,\,\, C_{XZ} > 1 + \sqrt{2c_{\lambda}\sum_{j=2}^{\infty} j^{-\alpha}}.
\end{align*}
Also, $C_\vp$ is assumed uniform over the class such that $|\la \vp_P, \phi_j\ra | \leq C_{\vp}j^{-\beta}$ for each $P \in \mcP(\alpha,\beta,\delta)$, with the structural function $\vp_P$ fixed given $P$. For notational convenience, $\mbE_{P_n}$ denotes the expectation w.r.t. the $n$-sample distribution under $P$.

Under the full eigenvalue ordering in Assumption 5.4, positivity and self-adjointness imply
\begin{align*}
    \lambda_{n,1} = \|T_n\|_{\textup{op}} \geq \frac{\langle 1,T_n1\rangle}{\|1\|_2^2} = \|f_{Z,n}\|_2^2 \geq \left(\int_0^1 f_{Z,n}(z)\,dz\right)^2 =1.
\end{align*}
The final inequality follows from Cauchy--Schwarz because $f_{Z,n}$ is a density on $[0,1]$. Hence $1/\lambda_{n,1}\leq1$ uniformly in $n$ and $P\in\mcP(\alpha,\beta,\delta)$. Together with $\sigma_{n,j}^2 \leq C_YC_Z\ljn$, the uniform two-sided bounds for $j \geq 2$, and the uniform coefficient bound with constant $C_\vp$, this controls all constants in Lemma \ref{lem bounds} and the upper-bound proofs uniformly over the class. The multiplicative constants in the tuning sequences are also chosen independently of $P$. Because the constants in Assumptions 5.1 and 5.4, together with $C_\vp$, are uniform over $\mcP(\alpha,\beta,\delta)$, the upper-bound arguments in Theorems 5.5 and 5.6 are also uniform over this class. In particular, for 
\begin{align*}
    J_n \asymp n^{(1-2\delta)/(2\beta+\alpha)},    
\end{align*}
there exists a constant $C<\infty$, independent of $P\in\mcP(\alpha,\beta,\delta)$, such that
\begin{align*}
    \sup_{P\in\mcP(\alpha,\beta,\delta)} \mbE_{P_n}\left[\left\|\hat{\vp}_{J_n}-\vp_P\right\|^2\right] \leq C n^{-(1-2\delta)(2\beta-1)/(2\beta+\alpha)}.    
\end{align*}
Moreover, when $\alpha+1/2>\beta$, the same uniform upper bound holds for the Tikhonov estimator with
\begin{align*}
    a_n\asymp n^{-(\alpha+4\delta\beta)/(2\beta+\alpha)}.
\end{align*}
\begin{thm}\label{thm minimax}
For $\alpha > 1$, $\beta > 1/2$, $0 \leq \delta \leq 1/2$,
\begin{equation}\label{eq minimax rate}
    \liminf_{n\to\infty} \inf_{\tilde{\vp}}\sup_{P\in\mcP(\alpha,\beta,\delta)}\, n^{(1-2\delta)[(2\beta-1)/(2\beta+\alpha)]}\, \mbE_{P_n}\left[\norm{\tilde{\vp}-\vp_P}^2\right] > 0. 
\end{equation}
\end{thm}
The lower bound in \eqref{eq minimax rate} together with the uniform upper bound above, shows that for each fixed $\delta<1/2$ the truncated estimator attains the minimax rate over $\mcP(\alpha,\beta,\delta)$. The Tikhonov estimator also attains the minimax rate, but only when $\alpha+1/2>\beta$. Plugging $\delta = 0$ into \eqref{eq minimax rate} recovers the rate exponent in \eqref{eq hh minimax} from \citet{hall2005nonparametric}. The deterioration in the convergence rate caused by instrument weakness when $\delta>0$ is unavoidable and cannot be eliminated by selecting an alternative regularization method.  At the weak instrument boundary $\delta = 1/2$,
\begin{equation}\label{eq minimax boundary}
    \liminf_{n\to\infty} \inf_{\tilde{\vp}}\sup_{P\in\mcP(\alpha,\beta,1/2)}\, \mbE_{P_n}\left[\norm{\tilde{\vp}-\vp_P}^2\right] > 0,
\end{equation}
so the minimax risk is bounded away from zero, and therefore there exists no estimator that is uniformly mean-square consistent over $\mcP(\alpha,\beta,1/2)$. The remark following the proof of Theorem \ref{thm minimax} shows that no estimator is uniformly consistent over $\mcP(\alpha,\beta,1/2)$ in the standard sense of convergence in probability.

The boundary $\delta=1/2$ is a consequence of the common localization factor $n^{-2\delta}$ in Assumption \ref{as ljn}(c). For each fixed $j\geq2$, $n\ljn\to\infty$ if $\delta<1/2$, whereas $n\ljn$ is bounded if $\delta=1/2$. The rate of localization may instead vary with $j$, as it does in Example \ref{ex normal cont}. It is then possible for $n\lambda_{n,2}$ to diverge while $n\ljn$ remains bounded for some $j>2$. In that case, the rate of $\lambda_{n,2}$ alone does not determine whether $\vp$ can be consistently estimated.

Theorem \ref{thm minimax} provides a lower bound on the worst-case MISE of every estimator. The upper and lower bounds (\eqref{eq ghjrocslow} and \eqref{eq minimax rate}) for the truncated series estimator match, whereas those (\eqref{eq gharocslow} and \eqref{eq minimax rate}) for the Tikhonov estimator do not match in the saturated case. The remaining question is whether the slower rate of the Tikhonov estimator in \eqref{eq gharocslow} can be improved by a different choice of $a_n$. The following result shows that it cannot.

\begin{thm}\label{thm tikhonov lower bound}
Let $\alpha>1$, $\beta\geq\alpha+1/2$ and $0\leq\delta<1/2$. For any deterministic $a>0$, let $\hat{\vp}_a=(aI+T_n)^{-1}\hat{r}_n$. Then,
\begin{equation}\label{eq tik lower}
    \liminf_{n\to\infty}\inf_{a>0}\sup_{P\in\mcP(\alpha,\beta,\delta)}\,\rho_n^{-1}\,\mbE_{P_n}\left[\norm{\hat{\vp}_a-\vp_P}^2\right]>0,
\end{equation}
where
\begin{align*}
    \rho_n=
    \begin{cases}
        n^{-(1-2\delta)[2\alpha/(3\alpha+1)]} &\textup{ if } \beta>\alpha+1/2,\\
        n^{-(1-2\delta)[2\alpha/(3\alpha+1)]}(\log(n))^{(\alpha+1)/(3\alpha+1)} &\textup{ if } \beta=\alpha+1/2.
    \end{cases}
\end{align*}
\end{thm}

Since $\rho_n$ is also the upper bound in \eqref{eq gharocslow}, which holds uniformly over $\mcP(\alpha,\beta,\delta)$, the choice of $a_n$ in Theorem \ref{thm saturated convergence rates} is rate-optimal among deterministic choices. With rate-optimal deterministic choices of the regularization parameters, the worst-case MISE of the Tikhonov estimator is therefore larger than that of the truncated estimator by a polynomial factor in $n$ if $\beta>\alpha+1/2$, and by a factor of order $(\log n)^{(\alpha+1)/(3\alpha+1)}$ if $\beta=\alpha+1/2$.

\section{Numerical results}\label{sec numerical}

\begin{figure}[ht!] 
    \centering
    \subfloat {{\includegraphics[width=16cm]{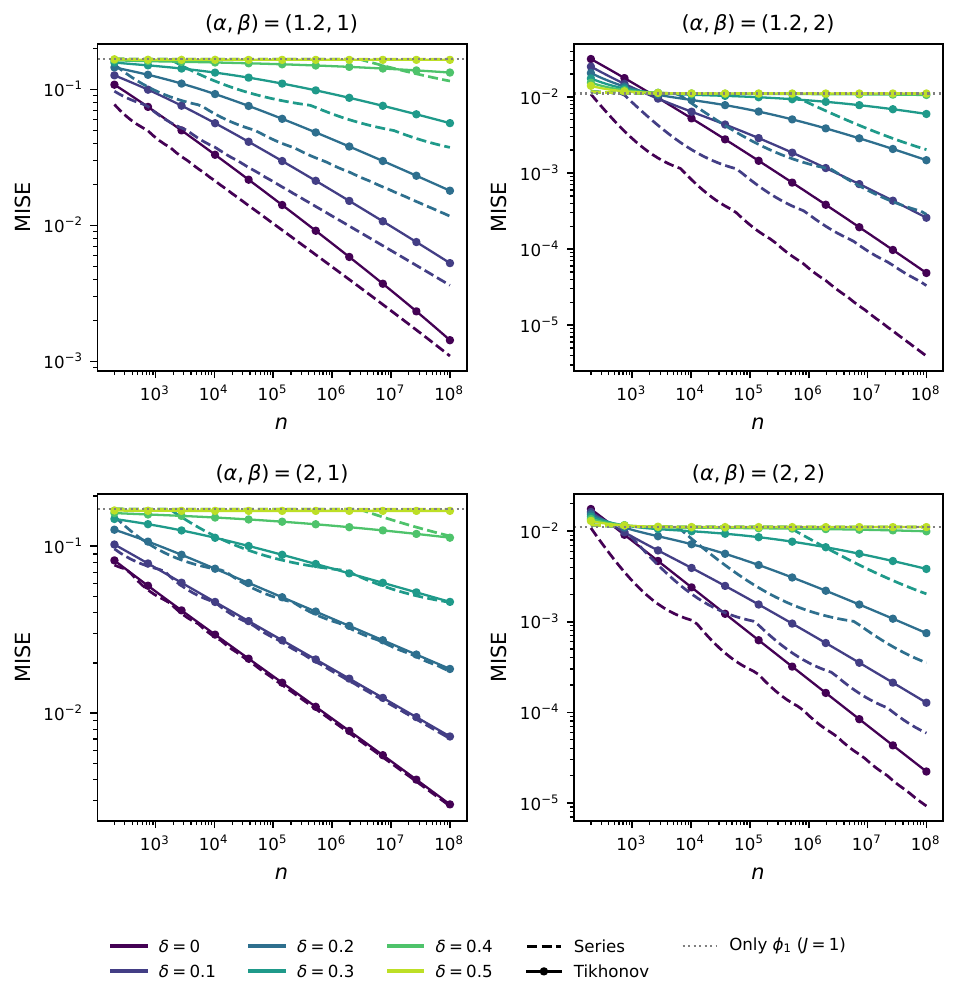} }}
    \caption{\footnotesize Exact MISEs for the truncated and Tikhonov estimators. Data-generating process of Section \ref{sec numerical}, with $\ljn = 0.2\,n^{-2\delta}(j-1)^{-\alpha}$ and $\la\vp,\phi_j\ra=((j-1)\pi)^{-\beta}$ for $2\leq j\leq L$.}
    \label{figure exact MISE}
\end{figure}

We illustrate the theoretical results using a data-generating process adapted from \citet{horowitz2009semiparametric}. The model is generated according to
\begin{equation*}
    Y = \vp(X)+U, \,\,\, \vp(x) = 0.5 + \sqrt{2}\sum_{j=2}^{L}((j-1)\pi)^{-\beta}\cos((j-1)\pi x)
\end{equation*}
and $(X,Z)$ are drawn from a joint distribution with density
\begin{equation}\label{eq mc joint density}
    f_{XZ,n}(x,z) = 1 + 2\sum_{j=2}^{L}\left(\frac{0.2}{n^{2\delta}(j-1)^{\alpha}}\right)^{1/2}\cos((j-1)\pi x)\cos((j-1)\pi z),
\end{equation}
for $L = 1000$. The finite-$L$ numerical design is a computational approximation to the infinite-dimensional theoretical sequence. Therefore, $\lambda_{n,1} = 1$, $\ljn = 0.2/n^{2\delta}(j-1)^{-\alpha}$ for $2 \leq j \leq L$, $\phi_1(w) = 1$ and $\phi_j(w) = \sqrt{2}\cos((j-1)\pi w)$, and the generalized Fourier coefficients are given by $\vp_1=0.5$ and $((j-1)\pi)^{-\beta}$ for $2\leq j\leq L$. Both $X$ and $Z$ have uniform marginals. Since the design has only $L$ components, $T_n$ has rank $L$, and parts (b) and (c) of Assumption \ref{as ljn} hold only for $j\leq L$. For fixed $L$, the truncated estimator with $J_n=L$ has no truncation bias and its MISE is $O(n^{-(1-2\delta)})$, so the rates in Theorems \ref{thm main convergence rates} and \ref{thm saturated convergence rates} do not describe this design as $n\to\infty$. The results below therefore illustrate the theoretical rates over the range of $n$ considered, where the optimal $J_n$ in Table \ref{table MISE} is at most 47. For computational purposes, truncate the series for $\vp$ and $f_{XZ,n}$ at $L=50$ for the Monte Carlo validation exercise in Appendix \ref{sec validation}. Samples from the joint distribution $f_{XZ,n}$ are obtained via the rejection sampling algorithm.\footnote{This algorithm samples $(\upsilon_1,\upsilon_2,\upsilon_3)$ uniformly from the cuboid with unit length and width, and height equal to $\max_{(x,z)\in[0,1]^2}f_{XZ}(x,z)$. The algorithm sets $(x,z) = (\upsilon_1,\upsilon_2)$ if $\upsilon_3\leq f_{XZ}(\upsilon_1,\upsilon_2)$, and discards the draw otherwise. This process is repeated until $n$ draws have been accepted \citep{robert1999monte}.} In the set-up for \citet{horowitz2009semiparametric}, the degree of endogeneity is quite low; when endogeneity is low, the strength of instruments has little effect on estimator properties. We therefore construct the error using the first-stage regression function $\Pi_n(z)=\mbE[X\mid Z=z]$ using \eqref{eq mc joint density}. Specifically, we set $V=X-\Pi_n(Z)$ and generate $U=V+\zeta$, $\zeta\sim N(0,0.09)$, where $\zeta$ is independent of $(X,Z)$. This generates a stronger degree of endogeneity while maintaining instrument validity, since $\mbE[U| Z]=\mbE[X-\Pi_n(Z)\mid Z]+\mbE[\zeta| Z]=0$. For Table \ref{table MISE}, we allow $(\alpha,\beta)\in\{(2,1),(1.2,2)\}$ to vary ill-posedness and the smoothness of the structural function, where the first combination satisfies $\beta < \alpha + 1/2$ for the rates of Theorem \ref{thm main convergence rates}, but the second does not. For Figure \ref{figure exact MISE}, we additionally allow $(\alpha,\beta)\in\{(1.2,1),(2,2)\}$. The rate of localization $\delta$ is varied over $\{0,0.1,0.2,0.3,0.4,0.5\}$. The regularization parameters $a_n$ and $J_n$ are chosen to minimize exact MISE.\footnote{Selecting regularization parameters in this manner is infeasible in practice, but it provides a fair basis for comparing the two estimators. Although there have been papers on regularization parameter selection in NPIV \citep[e.g.,][]{horowitz2014adaptive, centorrino2014data, chen2025adaptive}, the validity of these methods under weak identification is unknown. Data-driven regularization parameter selection is not the focus of this paper. A dedicated study on this question is of course an interesting avenue for future research.}  

\begin{table}[htbp]
\centering
\small
\begin{threeparttable}
\caption{Exact MISE ($\times 10^{3}$) under varying instrument strength}
\setlength{\tabcolsep}{7pt}
\begin{tabular}{@{}crrrrrrrr@{}}
\toprule
& \multicolumn{4}{c}{Series} & \multicolumn{4}{c}{Tikhonov} \\
\cmidrule(lr){2-5}\cmidrule(l){6-9}
$\delta$ & $n=10^{3}$ & $10^{5}$ & $10^{8}$ & Slope & $n=10^{3}$ & $10^{5}$ & $10^{8}$ & Slope \\
\midrule
\multicolumn{9}{@{}l}{\textit{Panel A: $(\alpha,\beta)=(2,1)$}} \\
\addlinespace[2pt]
0.0 & 50.9~{\scriptsize(3)} & 16.1~{\scriptsize(9)} & 2.78~{\scriptsize(47)} & $-0.255$~{\scriptsize$[-0.250]$} & 53.7 & 16.6 & 2.84 & $-0.257$~{\scriptsize$[-0.250]$} \\
0.1 & 73.7~{\scriptsize(2)} & 28.4~{\scriptsize(5)} & 7.05~{\scriptsize(19)} & $-0.202$~{\scriptsize$[-0.200]$} & 74.3 & 29.3 & 7.25 & $-0.203$~{\scriptsize$[-0.200]$} \\
0.2 & 97.7~{\scriptsize(2)} & 49.9~{\scriptsize(3)} & 17.8~{\scriptsize(8)} & $-0.151$~{\scriptsize$[-0.150]$} & 103 & 52.2 & 18.4 & $-0.151$~{\scriptsize$[-0.150]$} \\
0.3 & 167~{\scriptsize(1)} & 85.2~{\scriptsize(2)} & 46.2~{\scriptsize(3)} & $-0.100$~{\scriptsize$[-0.100]$} & 133 & 91.9 & 46.5 & $-0.100$~{\scriptsize$[-0.100]$} \\
0.4 & 167~{\scriptsize(1)} & 167~{\scriptsize(1)} & 115~{\scriptsize(2)} & $-0.080$~{\scriptsize$[-0.050]$} & 155 & 142 & 113 & $-0.036$~{\scriptsize$[-0.050]$} \\
0.5 & 167~{\scriptsize(1)} & 167~{\scriptsize(1)} & 167~{\scriptsize(1)} & $0.000$~{\scriptsize$[0.000]$} & 163 & 163 & 163 & $0.000$~{\scriptsize$[0.000]$} \\
\addlinespace[6pt]
\multicolumn{9}{@{}l}{\textit{Panel B: $(\alpha,\beta)=(1.2,2)$}} \\
\addlinespace[2pt]
0.0 & 2.85~{\scriptsize(2)} & 0.209~{\scriptsize(4)} & 0.00393~{\scriptsize(13)} & $-0.577$~{\scriptsize$[-0.577]$} & 15.5 & 1.72 & 0.0485 & $-0.523$~{\scriptsize$[-0.522]$} \\
0.1 & 8.51~{\scriptsize(2)} & 0.825~{\scriptsize(3)} & 0.0331~{\scriptsize(7)} & $-0.469$~{\scriptsize$[-0.462]$} & 13.4 & 3.21 & 0.258 & $-0.378$~{\scriptsize$[-0.417]$} \\
0.2 & 11.2~{\scriptsize(1)} & 2.73~{\scriptsize(2)} & 0.286~{\scriptsize(4)} & $-0.332$~{\scriptsize$[-0.346]$} & 12.8 & 6.79 & 1.47 & $-0.240$~{\scriptsize$[-0.313]$} \\
0.3 & 11.2~{\scriptsize(1)} & 11.1~{\scriptsize(1)} & 2.03~{\scriptsize(2)} & $-0.306$~{\scriptsize$[-0.231]$} & 12.4 & 10.0 & 5.97 & $-0.089$~{\scriptsize$[-0.209]$} \\
0.4 & 11.2~{\scriptsize(1)} & 11.1~{\scriptsize(1)} & 11.1~{\scriptsize(1)} & $0.000$~{\scriptsize$[-0.115]$} & 12.0 & 11.0 & 10.6 & $-0.006$~{\scriptsize$[-0.104]$} \\
0.5 & 11.2~{\scriptsize(1)} & 11.1~{\scriptsize(1)} & 11.1~{\scriptsize(1)} & $0.000$~{\scriptsize$[0.000]$} & 11.7 & 11.1 & 11.1 & $0.000$~{\scriptsize$[0.000]$} \\
\bottomrule
\end{tabular}
\begin{tablenotes}[flushleft]
\footnotesize
\item \textit{Notes:} The exact mean integrated squared error of each estimator, multiplied by $10^{3}$, at the oracle regularization parameter. Data-generating process of Section \ref{sec numerical}, with $\ljn = 0.2\,n^{-2\delta}(j-1)^{-\alpha}$ and $\la\vp,\phi_j\ra=((j-1)\pi)^{-\beta}$ for $2\leq j\leq L$. ``Slope'' is the least-squares slope of $\log$ MISE on $\log n$ over $n\in\{10^{6},10^{7},10^{8}\}$. The rates implied by Theorems \ref{thm main convergence rates} and \ref{thm saturated convergence rates} are in square brackets.
\label{table MISE}
\end{tablenotes}
\end{threeparttable}
\end{table}

Table \ref{table MISE} reports the exact MISE for the truncated and Tikhonov estimators with $n \in \{10^3, 10^5, 10^8\}$ across a range of values for the localization parameter $\delta$. Panel A considers $(\alpha,\beta) = (2,1)$, the setting for Theorem \ref{thm main convergence rates}, with $\beta < \alpha + 1/2$. The slope column reports the least-squares slope of $\log$ MISE on $\log n$ over $n \in \{10^6, 10^7, 10^8\}$, and therefore shows the numerical rate of decay of the MISE over this range of $n$, with the implied rate from Theorem \ref{thm main convergence rates} shown in brackets. For $\delta \leq 0.3$, the numerical rates are close to the implied rates for both estimators. The rate falls linearly in $\delta$, from 0.25 at $\delta = 0$ to 0.10 at $\delta = 0.3$, reflecting the factor $(1 - 2\delta)$. Each increase of $0.1$ in $\delta$ removes a fifth of the strong-instrument rate. The optimal $J_n$ for the truncated estimator is reported; under strong identification, the optimal $J_n$ increases substantially as the sample size increases. For $\delta = 0.4$, the data provide information about the underlying data-generating process so slowly that even with 100,000, the optimal $J_n$ is still 1, and the computed convergence rates do not closely estimate the implied rates. Since $\ljn \propto n^{-2\delta}$, each weakly identified coefficient of $\varphi$ is estimated with the precision of a sample of effective size proportional to $n^{1 - 2\delta}$, which at $\delta = 0.4$ and $n = 10^8$ is still only about $40$. At $\delta = 1/2$, the contribution from the weakly identified components no longer vanishes with $n$, so the total MISE approaches a positive constant.

Panel B considers $(\alpha,\beta)=(1.2,2)$, for  which $\beta>\alpha+1/2$. In the infinite-dimensional model, Theorems \ref{thm saturated convergence rates} and \ref{thm tikhonov lower bound} establish that, for each fixed $\delta<1/2$, the worst-case MISE of the Tikhonov estimator converges more slowly than that of the truncated estimator. At $\delta=0$, the numerical slopes of $-0.577$ for the truncated estimator and $-0.523$ for the Tikhonov estimator are close to the implied slopes of $-0.577$ and $-0.522$. For larger $\delta$, the agreement is weaker over this range of $n$. For stronger instrument strengths, $J_n$ is increasing more slowly here than in Panel A. The larger $\beta$ leads to a smoother structural function; therefore higher-order coefficients are smaller, so the bias-reducing gains for estimating these coefficients relative to the increases in variance are only present for larger $n$. With $\delta = 0.3$, the Tikhonov estimator has the smaller MISE at $n = 10^5$, since it can partially use weakly identified components that the truncated estimator must either include in full or exclude.

Figure \ref{figure exact MISE} plots the exact MISE against $n$ across the designs of Table \ref{table MISE}, but also $(\alpha,\beta)\in\{(1.2,1),(2,2)\}$. The figure shows three important features of weak identification. First, for large $\delta$, the truncated estimator may remain on the MISE dotted line when exploiting only the first eigenfunction. This matches Table \ref{table MISE}, where with weaker instruments, the truncated estimator needs increasingly large sample sizes before it is optimal to estimate the second coefficient of $\vp$. This always occurs out to larger sample sizes for larger $\beta$. Second, in the saturated model with $(\alpha,\beta)=(1.2,2)$, the truncated estimator gives a much lower MISE with stronger instruments. As the instrument becomes weaker, larger sample sizes are required for the truncated estimator to outperform the Tikhonov estimator. For example, when $\delta=0.3$, the truncated estimator has a higher MISE at $n=10^5$ but a lower MISE at $n=10^8$, whereas for $\delta=0.4$, the Tikhonov estimator continues to have a lower MISE even at $n=10^8$. Third, estimator behavior is most similar between the estimators in the $(\alpha,\beta) = (2, 1)$ design; however, this design combines a stronger degree of ill-posedness with a less smooth structural function, and both estimators have larger MISEs and slower rates of convergence here than in the other configurations.

\section{Conclusion}\label{sec conclusion}

This paper develops a characterization of weak instruments in NPIV models using a drifting sequence of operators that approaches instrument irrelevance. This separates instrument weakness, which arises from eigenvalues shrinking with $n$, from ill-posedness, which arises from eigenvalues approaching zero across higher-order components at any fixed $n$. We derive convergence rates for Tikhonov-regularized and truncated series estimators and establish the corresponding minimax rate. For $\delta<1/2$, the truncated estimator attains this rate, while Tikhonov does so when it is unsaturated, while no estimator is uniformly consistent over the class considered for $\delta=1/2$. When $\delta=0$, the results reduce to the established strong-instrument rates of \citet{hall2005nonparametric}.

More broadly, the analysis shows that weak identification and ill-posedness are distinct but compounding sources of difficulty in NPIV estimation. Instrument weakness effectively reduces the information available for estimating the weakly identified components, and regularization cannot eliminate the resulting loss in convergence rate. An interesting implication is that the absolute cost of weak instruments is largest precisely in settings where NPIV estimation would otherwise be relatively favorable, with a smoother structural function and a lower degree of ill-posedness. Nevertheless, sufficiently mild weakness still permits consistent estimation of $\vp$, albeit at slower rates. When the weakly identified components share a common localization rate, the boundary $\delta=1/2$ is the same as in linear IV models \citep{staiger1997, hahn2002discontinuities}, despite the additional ill-posedness of the NPIV problem. At the limiting case of instrument irrelevance, only the level $\mbE[\vp(X)]$ remains identified.

An important extension is considering the validity of data-driven methods for selecting the regularization parameters such as those in \citet{horowitz2014adaptive} and \cite{chen2025adaptive}, as the optimal rates for these tuning parameters are dependent on $\delta$. A further open question is identification-robust testing in the NPIV model; \cite{antoine2023identification} develop identification-robust procedures with a nonparametric first stage, but assume a linear structural function. Another open question is whether imposing additional structure, such as monotonic shape restrictions \citep{chetverikov2017nonparametric}, can help improve convergence rates with weak instruments.

\bibliographystyle{apalike}
\bibliography{references}

\appendix

\section{Extension to an estimated operator}\label{sec extension}

In this appendix, we show that the MISE upper bounds in Theorems \ref{thm main convergence rates} and \ref{thm saturated convergence rates} and the minimax rate in Theorem \ref{thm minimax} continue to hold when $f_{XZ,n}$ and $T_n$ are unknown, under additional conditions on the approximating spaces. Since $\hat{r}_n$ also depends on $f_{XZ,n}$, we estimate both $T_n$ and $r_n$. Define the operator $K_n:\lt\to\lt$ such that
\begin{align*}
    (K_nh)(z)=\intu h(x)f_{XZ,n}(x,z)dx,
\end{align*}
so $T_n=K_n^*K_n$. Let $p(x)=(p_1(x),\hdots,p_m(x))'$ and $q(z)=(q_1(z),\hdots,q_m(z))'$ consist of prespecified orthonormal functions in $\lt$, and let $\Pi_p$ and $\Pi_q$ denote the orthogonal projections onto their respective spans. The dimension $m$ depends on $n$ and is chosen below. Identifying functions in these spaces with their coefficient vectors, we have
\begin{align*}
    G=\Pi_qK_n\Pi_p=\mbE[q(Z)p(X)'], \,\,\, \xi=\Pi_qK_n\vp=\mbE[q(Z)Y].
\end{align*}
Using the same observations, we estimate $G$ and $\xi$ by
\begin{align*}
    \hat{G}=\frac{1}{n}\sumin q(Z_i)p(X_i)', \,\,\, \hat{\xi}=\frac{1}{n}\sumin q(Z_i)Y_i,
\end{align*}
and define $\hat{T}_m=\hat{G}'\hat{G}$ and $\hat{r}_m=\hat{G}'\hat{\xi}$. The feasible counterparts of the truncated estimator $\vphj$ and the Tikhonov estimator $\vpha$, denoted by $\tvp_{J_n}$ and $\tvp_{a_n}$, replace $T_n$ and $\hat{r}_n$ with $\hat{T}_m$ and $\hat{r}_m$, and are defined in the following theorem.

\begin{thm}\label{thm estimated T}
Let Assumptions \ref{as vpj}, \ref{as triangular}, and \ref{as ljn} hold, except that $f_{XZ,n}$ and $T_n$ are unknown. Let $J_n$ and $a_n$ be as in Theorems \ref{thm main convergence rates} and \ref{thm saturated convergence rates}, and let $s_m=n^{-\delta}m^{-\alpha/2}$. Let $c_\sigma$ and $C$ be positive constants independent of $n$. In each part, assume that
\begin{equation}\label{estT1}
    \|(I-\Pi_p)\vp\|\leq Cm^{1/2-\beta}
\end{equation}
at the dimension $m$ specified in that part.

    (i) Let $m=J_n$ and assume that
\begin{equation}\label{estT2}
    \|\Pi_qK_n(I-\Pi_p)\vp\|\leq Cs_m m^{1/2-\beta}, \,\,\, \sigma_{\min}(G)\geq c_\sigma s_m,
\end{equation}
where $\sigma_{\min}(G)$ denotes the smallest singular value of $G$ and $c_\sigma$ is known. Let $\hat{G}^\dagger$ be obtained by inverting the singular values of $\hat{G}$ greater than or equal to $c_\sigma s_m/2$ and setting the remaining ones equal to zero. Then, the truncated estimator $\tvp_{J_n}=\hat{G}^\dagger\hat{\xi}$ satisfies the MISE upper bound in \eqref{eq ghjroc} or \eqref{eq ghjrocslow}, as applicable.

    (ii) Let $m=\lceil(a_n n^{2\delta})^{-1/\alpha}\rceil$ and assume that
\begin{equation}\label{estT3}
    \|K_n-\Pi_qK_n\Pi_p\|_{\textup{op}}\leq Cs_m.
\end{equation}
Then, the Tikhonov estimator $\tvp_{a_n}=(\hat{T}_m+a_n I)^{-1}\hat{r}_m$ satisfies the MISE upper bound in \eqref{eq gharoc} or \eqref{eq gharocslow}, as applicable.
\end{thm}

Condition \eqref{estT1} requires the prespecified functions of $x$ to approximate $\vp$ at the rate implied by Assumption \ref{as triangular} for the eigenfunctions of $T_n$, which need not be known. In \eqref{estT2}, the first inequality bounds the effect of the omitted component of $\vp$ on the $m$ moments in $\xi$, while the second limits the amplification of estimation error when inverting $G$. Condition \eqref{estT3} requires $\Pi_qK_n\Pi_p$ to attain the best rank-$m$ approximation rate for $K_n$, since the smallest possible error in operator norm is $\sqrt{\lambda_{n,m+1}}$. At a given $m$, \eqref{estT1} and \eqref{estT3} imply the first inequality in \eqref{estT2}.

To extend Theorem \ref{thm minimax}, take $p=(\phi_1,\hdots,\phi_m)'$ and $q=(\psi_1,\hdots,\psi_m)'$ from its proof and fix the tuning sequences independently of the distribution. Denote by $\mcP_{\textup{est}}(\alpha,\beta,\delta)$ the class satisfying the distributional restrictions of $\mcP(\alpha,\beta,\delta)$ and the conditions in both parts of Theorem \ref{thm estimated T} at their respective dimensions, with $c_\sigma$ and $C$ uniform over the class. For each alternative in the proof of Theorem \ref{thm minimax}, \eqref{estT1} follows from Lemma \ref{lem bounds}(iii), and
\begin{align*}
    \Pi_qK_n(I-\Pi_p)\vp=0, \,\,\, \sigma_{\min}(G)=\sqrt{\lambda_{n,m}}, \,\,\,
    \|K_n-\Pi_qK_n\Pi_p\|_{\textup{op}}=\sqrt{\lambda_{n,m+1}}.
\end{align*}
Hence, for $c_\sigma$ sufficiently small and $C$ sufficiently large, the class contains all these alternatives. The lower bound in \eqref{eq minimax rate} holds even when $f_{XZ,n}$ and $T_n$, which are common to the alternatives, are known. It therefore continues to hold when both are unknown.

Together with the uniform upper bound in Theorem \ref{thm estimated T}(i), this shows that, for each fixed $\delta<1/2$, the truncated estimator $\tvp_{J_n}$ attains the minimax rate
\begin{align*}
    n^{-(1-2\delta)[(2\beta-1)/(2\beta+\alpha)]}
\end{align*}
over $\mcP_{\textup{est}}(\alpha,\beta,\delta)$. By Theorem \ref{thm estimated T}(ii), the Tikhonov estimator $\tvp_{a_n}$ also attains this rate when $\beta<\alpha+1/2$. At $\delta=1/2$, the two alternatives in the remark following the proof of Theorem \ref{thm minimax} rule out uniform consistency over $\mcP_{\textup{est}}(\alpha,\beta,1/2)$ both in mean square and in probability.

\section{Proofs}\label{sec proofs}

\begin{proof}[Proof of Theorem \ref{thm l1phi1}]
Given independence, $T_0h = \|f_Z\|^2 \la f_X, h \ra f_X$, and so $T_0 f_X = \|f_X\|^2 \|f_Z\|^2 f_X$. Then, every eigenfunction associated with an eigenvalue $\mu \neq 0$ lies in $\textup{span}(f_X)$, since $h = \mu^{-1}T_0 h$ by definition. Hence, the unique positive eigenvalue is $\lambda_{0,1} = \|f_X\|^2 \|f_Z\|^2$, with eigenspace $\textup{span}(f_X)$, and positively oriented eigenfunction $\phi_{0,1} = f_X / \|f_X\|$. Consequently, the null space of $T_0$ is $f_X^{\perp}$, which has codimension one in $\lt$, and therefore is infinite-dimensional. \QEDB 
\end{proof}

\begin{lem}\label{lem bounds}
Let Assumptions \ref{as vpj}, \ref{as triangular}, and \ref{as ljn} hold. Then, (i) $\left|r_{n,j}/\ljn\right| \leq Cj^{-\beta}$; (ii) $\mbE[\hat{r}_{n,j}] = r_{n,j}$, $\mbV(\hat{r}_{n,j}) = \sigma_{n,j}^2/n$, where $\sigma_{n,j}^2 \leq C_Y  C_Z \ljn$; (iii) for sufficiently large $n$ and every $J \geq 1$,
\begin{align*}
    \sumjJ \frac{1}{\ljn} \leq CJ^{\alpha+1}n^{2\delta}, \,\,\, \sum_{j=J+1}^{\infty} \ljn \leq CJ^{1-\alpha}n^{-2\delta}, \,\,\, \sum_{j=J+1}^{\infty} \vp_j^2 \leq CJ^{-(2\beta-1)}.
\end{align*}
Furthermore, 
\begin{align*}
    \displaystyle\sum_{j=1}^{J} \displaystyle\frac{\vp_j^2}{\ljn^2} \leq Cn^{4\delta}
    \begin{cases}
        J^{2\alpha - 2\beta +1} \,\,\, &\textup{ if } \beta < \alpha + \frac{1}{2}, \\
        \log (J+1) \,\,\, &\textup{ if } \beta = \alpha + \frac{1}{2}, \\
        1 \,\,\, &\textup{ if } \beta > \alpha + \frac{1}{2}, 
    \end{cases}
\end{align*}
where the final bound is independent of $J$, and therefore holds for $J = \infty$.

\end{lem}
\begin{proof}[Proof of Lemma \ref{lem bounds}]
Let $C < \infty$ denote a generic positive constant, whose value may change. For (i), $T_n \phi_j = \ljn \phi_j$ for each $n,j$, and $r_{n,j} = \la T_n\vp, \phi_j \ra = \la \vp, T_n\phi_j \ra = \ljn \vp_j$ as $T_n$ is self-adjoint. Therefore, $r_{n,j}/\ljn = \vp_j$. The bound follows from Assumption \ref{as vpj}. For (ii), define
\begin{align*}
    g_{n,j}(z) = \intu \phi_j(w) f_{XZ,n}(w,z)dw.
\end{align*}
Iterated expectations therefore give $\mbE[Yg_{n,j}(Z)] = r_{n,j}$, and define $\sigma_{n,j}^2 = \mbV(Yg_{n,j}(Z))$. Then,
\begin{align*}
    \sigma_{n,j}^2 \leq \mbE[Y^2g_{n,j}(Z)^2] = \mbE[\mbE[Y^2|Z]g_{n,j}(Z)^2] \leq C_Y \intu g_{n,j}^2(z)f_{Z,n}(z)dz   \leq C_YC_Z \intu g_{n,j}^2(z)dz.  
\end{align*}
Since $\int g_{n,j}^2(z)dz = \la \phi_j, T_n\phi_j \ra = \ljn$, $\sigma_{n,j}^2 \leq C_Y  C_Z \ljn$. For (iii), $\lambda_{n,1} \to \lambda_1 > 0$ implies that $\lambda_{n,1}$ is bounded away from zero for sufficiently large $n$, and $\ljn \geq cj^{-\alpha} n^{-2\delta}$ for all $j \geq 2$ by Assumption \ref{as ljn}(c). Therefore, there exists $C <\infty$ such that $1/\lambda_{n,1} \leq C$ and $1/\ljn \leq Cj^{\alpha}n^{2\delta}$, so
\begin{align*}
    \sum_{j=1}^J \frac{1}{\ljn} \leq C + Cn^{2\delta} \sum_{j=1}^J j^{\alpha} \leq CJ^{\alpha+1}n^{2\delta},
\end{align*}
where the constant $C$ is absorbed because $J,n^{2\delta} \geq 1$, and similarly,
\begin{align*}
    \sum_{j = J+1}^{\infty} \ljn \leq Cn^{-2\delta}\sum_{j = J+1}^{\infty}j^{-\alpha} \leq  CJ^{1-\alpha}n^{-2\delta},
\end{align*}
where the final inequality follows as $\alpha >1$. Also, $\vp_j^2 \leq Cj^{-2\beta}$ by Assumption \ref{as vpj}, so $\beta > 1/2$ gives
\begin{align*}
    \sum_{j = J+1}^{\infty} \vp_j^2 \leq C \sum_{j = J+1}^{\infty} j^{-2\beta} \leq C J^{-(2\beta-1)}.
\end{align*}
Next, $\vp_1^2 / \lambda_{n,1}^2 = O(1)$, and for $j \geq 2$, $\vp_j^2 / \ljn^2 \leq C j^{2\alpha - 2\beta}n^{4\delta}$, so
\begin{align*}
    \sum_{j=1}^{J} \frac{\vp_j^2}{\ljn^2} \leq C + Cn^{4\delta}\sum_{j=2}^{J} j^{2\alpha - 2\beta}.
\end{align*}
If $\beta < \alpha + 1/2$, then $2\alpha - 2\beta > -1$, so $\sum_{j=2}^J j^{2\alpha - 2\beta} \leq CJ^{2\alpha - 2\beta + 1}$. If $\beta = \alpha + 1/2$, then $2\alpha - 2\beta = -1$ and the sum is harmonic, so $\sum_{j=2}^J j^{-1} \leq \log J$. If $\beta > \alpha + 1/2$, then $2\alpha - 2\beta < -1$ and $\sum_{j=2}^{\infty} j^{2\alpha - 2\beta}$ converges. If $\beta<\alpha+1/2$, the additive constant is absorbed using $n^{4\delta}\geq1$ and $J^{2\alpha-2\beta+1}\geq1$. If $\beta=\alpha+1/2$, it is absorbed using $n^{4\delta}\geq1$ and $\log(J+1)\geq\log 2$. If $\beta>\alpha+1/2$, convergence of $\sum_{j=2}^{\infty}j^{2\alpha-2\beta}$ bounds the sum independently of $J$, and the remaining finite constant is absorbed into $Cn^{4\delta}$ because $n^{4\delta}\geq 1$. These arguments give the stated bounds. \QEDB
\end{proof}

\begin{proof}[Proof of Theorem \ref{thm main convergence rates}]
We first work through the details for $\vpha$ and then adapt to $\vphj$. \citet{horowitz2009semiparametric} shows that the MISE for $\vpha$ can be decomposed into 
\begin{equation*}
    \mbE\left[\norm{\vpha - \vp}^2\right] = \mbE\left[\norm{(a_n I + T_n)^{-1}(\hat{r}_n-r_n)}^2\right] + \norm{(a_n I + T_n)^{-1}r_n - \vp}^2
\end{equation*}
as $\mbE[\hat{r}_n] = r_n$. After expanding out the eigenbasis,
\begin{equation}\label{eq intvar}
    \mbE\left[\norm{(a_n I + T_n)^{-1}(\hat{r}_n-r_n)}^2\right] = \frac{1}{n}\sumjinf\frac{\sigma_{n,j}^2}{(\ljn+a_n)^2}.
\end{equation}
Lemma \ref{lem bounds} gives $\sigma_{n,j}^2 \leq C\ljn$ for $C = C_Y C_Z$, so
\begin{equation}\label{eq intvar expand}
    \mbE\left[\norm{(a_n I + T_n)^{-1}(\hat{r}_n-r_n)}^2\right] \leq \frac{C}{n}\sumjinf\frac{\ljn}{(\ljn+a_n)^2} \leq \frac{C}{n}\left(J^{\alpha+1}n^{2\delta} + \frac{J^{1-\alpha}n^{-2\delta}}{a_n^2}\right),
\end{equation}
where the final bound follows as
\begin{align*}
    \displaystyle\frac{\ljn}{(\ljn + a_n)^2} \leq 
    \begin{cases}
        \displaystyle\frac{1}{\ljn}
        \,\,\, &\textup{ if } j \leq J, \\
        \displaystyle\frac{\ljn}{a_n^2}
        \,\,\, &\textup{ if } j > J.
    \end{cases}
\end{align*}
The terms in \eqref{eq intvar expand} are balanced by taking $J \asymp (a_n n^{2\delta})^{-1/\alpha}$, and so
\begin{equation}\label{eq intvar bound}
    \mbE\left[\norm{(a_n I + T_n)^{-1}(\hat{r}_n-r_n)}^2\right] = O\left(n^{-(1-2\delta)}(a_n n^{2\delta})^{-(\alpha+1)/\alpha}\right).
\end{equation}
For the integrated squared bias,
\begin{equation*}
    \norm{(a_n I + T_n)^{-1}r_n - \vp}^2 = a_n^2\sumjinf\frac{\vp_j^2}{(\ljn+a_n)^2}.
\end{equation*}
Splitting the sum at $j = J$ yields
\begin{align*}
    \displaystyle\frac{a_n^2}{(\ljn + a_n)^2}\leq 
    \begin{cases}
        \displaystyle\frac{a_n^2}{\ljn^2}
        \,\,\, &\textup{ if } j \leq J, \\
        1
        \,\,\, &\textup{ if } j > J,
    \end{cases}
\end{align*}
so
\begin{align*}
    \norm{(a_n I + T_n)^{-1}r_n - \vp}^2 \leq a_n^2\sum_{j=1}^J \frac{\vp_j^2}{\ljn^2} + \sum_{j =J+1}^{\infty} \vp_j^2 \leq C(a_n n^{2\delta})^2J^{2\alpha - 2\beta +1} + CJ^{-(2\beta-1)}
\end{align*}
by Lemma \ref{lem bounds}, as $\beta < \alpha + 1/2$. Taking $J \asymp (a_n n^{2\delta})^{-1/\alpha}$ again yields
\begin{align}\label{eq intsqbias bound}
    \norm{(a_n I + T_n)^{-1}r_n - \vp}^2 = O\left((a_n n^{2\delta})^{(2\beta-1)/\alpha}\right).
\end{align}
Combining \eqref{eq intvar bound} and \eqref{eq intsqbias bound} gives
\begin{align}\label{eq tik rate unbalanced}
    \mbE\left[\norm{\vpha - \vp}^2\right] = O\left(n^{-(1-2\delta)}(a_n n^{2\delta})^{-(\alpha+1)/\alpha} + (a_n n^{2\delta})^{(2\beta-1)/\alpha}\right).
\end{align}
These rates are balanced for $a_n n^{2\delta} \asymp n^{-(1-2\delta)\alpha/(2\beta+\alpha)}$, which gives $a_n \asymp n^{-(\alpha + 4\delta \beta)/(2\beta+\alpha)}$. Substituting into \eqref{eq tik rate unbalanced} gives
\begin{align*}
    \mbE\left[\norm{\vpha - \vp}^2\right] = O\left(n^{-(1-2\delta)[(2\beta-1)/(2\beta+\alpha)]}\right).
\end{align*}

For the truncated estimator, the population and sample truncated solutions are
\begin{align*}
    \vpj = \sumjJn \frac{r_{n,j}}{\ljn}\phi_j = \sumjJn \vp_j\phi_j, \,\,\, \vphj = \sumjJn \frac{\hat{r}_{n,j}}{\ljn}\phi_j,
\end{align*}
and so
\begin{align*}
        \mbE\left[\norm{\vphj - \vp}^2\right] = \frac{1}{n}\sumjJn \frac{\sigma_{n,j}^2}{\ljn^2} + \sum_{j=J_n+1}^{\infty} \vp_j^2 \leq \frac{C}{n}\sumjJn \frac{1}{\ljn} + \sum_{j=J_n+1}^{\infty} \vp_j^2.
\end{align*}
Lemma \ref{lem bounds} then gives
\begin{align}\label{eq series rate unbalanced}
    \mbE\left[\norm{\vphj - \vp}^2\right] = O\left(n^{-(1-2\delta)}J_n^{\alpha+1} + J_n^{-(2\beta-1)} \right).
\end{align}
Balancing these terms gives $J_n \asymp n^{(1-2\delta)/(2\beta+\alpha)}$, and substituting back into \eqref{eq series rate unbalanced} then gives
\begin{align*}
    \mbE\left[\norm{\vphj - \vp}^2\right] = O\left(n^{-(1-2\delta)[(2\beta-1)/(2\beta+\alpha)]}\right). \tag*{\QEDB}
\end{align*}
\end{proof}

\begin{proof}[Proof of Theorem \ref{thm saturated convergence rates}]
The integrated variance rate in \eqref{eq intvar bound} is unchanged, as it is not dependent on the relationship between $\alpha$ and $\beta$. Consider $\beta > \alpha + 1/2$. For the integrated squared bias,
\begin{align}\label{eq intsqbias slow}
    \norm{(a_n I + T_n)^{-1}r_n - \vp}^2 \leq a_n^2\sum_{j=1}^{\infty} \frac{\vp_j^2}{\ljn^2} = O\left((a_n n^{2\delta})^2\right)
\end{align}
follows from Lemma \ref{lem bounds}. Therefore, \eqref{eq intvar bound} and \eqref{eq intsqbias slow} give
\begin{align*}
    \mbE\left[\norm{\vpha - \vp}^2\right] = O\left(n^{-(1-2\delta)}(a_n n^{2\delta})^{-(\alpha+1)/\alpha} + (a_n n^{2\delta})^2\right).
\end{align*}
These terms are balanced by taking $a_n \asymp n^{-(\alpha + 2\delta(2\alpha +1))/(3\alpha+1)}$, which gives
\begin{align*}
    \mbE\left[\norm{\vpha - \vp}^2\right] = O\left(n^{-(1-2\delta)[2\alpha/(3\alpha+1)]}\right).
\end{align*}
Now consider $\beta = \alpha + 1/2$ with $\delta < 1/2$. Splitting the bias at $J \asymp (a_n n^{2\delta})^{-1/\alpha}$ as in \eqref{eq intvar bound}, then
\begin{align*}
    \norm{(a_n I + T_n)^{-1}r_n - \vp}^2 \leq a_n^2\sum_{j=1}^{J} \frac{\vp_j^2}{\ljn^2} + \sum_{j=J+1}^{\infty} \vp_j^2 &\leq C(a_n n^{2\delta})^2 \log (J+1) + CJ^{-(2\beta-1)} \notag \\
    &= O\left((a_n n^{2\delta})^2\log\left((a_n n^{2\delta})^{-1}\right)\right),
\end{align*}
since $J^{-(2\beta-1)}\asymp(a_n n^{2\delta})^{(2\beta-1)/\alpha}=(a_n n^{2\delta})^2$, where the final equality follows from $\beta=\alpha+1/2$, and $\log(J+1)\leq C\log\left((a_n n^{2\delta})^{-1}\right)$ for sufficiently small $a_n n^{2\delta}$. Therefore,
\begin{align}\label{eq tik rate boundary}
    \mbE\left[\norm{\vpha - \vp}^2\right] = O\left(n^{-(1-2\delta)}(a_n n^{2\delta})^{-(\alpha+1)/\alpha} + (a_n n^{2\delta})^2 \log ((a_n n^{2\delta})^{-1})\right).
\end{align}
The terms in \eqref{eq tik rate boundary} are balanced for $a_n \asymp n^{-[\alpha + 2\delta(2\alpha+1)]/(3\alpha+1)} \log (n)^{-\alpha/(3\alpha + 1)}$, so
\begin{align*}
    \mbE\left[\norm{\vpha - \vp}^2\right] = O\left(n^{-(1-2\delta)[2\alpha/(3\alpha+1)]}(\log (n))^{(\alpha+1)/(3\alpha +1)}\right).
\end{align*}
If $\delta = 1/2$, take $a_n \asymp n^{-1}$, such that $a_n n^{2\delta} \asymp 1$. The integrated variance becomes $O(1)$, and $\norm{(a_n I + T_n)^{-1}r_n - \vp}^2 \leq \norm{\vp}^2 = O(1)$, so $\mbE[\norm{\vpha - \vp}^2] = O(1)$.

For the truncated estimator, we only require 
\begin{align*}
    \sumjJn \frac{1}{\ljn} \leq CJ_n^{\alpha+1}n^{2\delta}, \,\,\, \sum_{j=J_n+1}^{\infty}\vp_j^2 \leq C J_n^{-(2\beta-1)},
\end{align*}
and therefore the integrated variance and integrated squared bias continue to be rate-balanced at $J_n \asymp n^{(1-2\delta)/(2\beta+\alpha)}$, so
\begin{align*}
    \mbE\left[\norm{\vphj - \vp}^2\right] = O\left(n^{-(1-2\delta)[(2\beta-1)/(2\beta+\alpha)]}\right). \tag*{\QEDB}
\end{align*}
\end{proof}

\begin{proof}[Proof of Theorem \ref{thm minimax}]
Consider the orthonormal basis $\{\phi_j\}_{j \in \mbN}$ given by
\begin{align*}
    \phi_1(x) = 1, \,\,\, \phi_j(x) = \sqrt{2}\cos{((j-1)\pi x)}\,\,\, \textup{for } j \geq 2.
\end{align*}
Since $\alpha > 1$ by Assumption \ref{as ljn}, $\sum_{j=2}^{\infty}j^{-\alpha} < \infty$. Let $c = (\sum_{j=2}^{\infty}j^{-\alpha})^{-1}$. Therefore, there exist mutually disjoint intervals $\{\mcI_j\}_{j \geq 2}$ in $[0,1]$ such that $\mcI_j$ has length $\ell_j = cj^{-\alpha}$ for each $j$. For each $j \geq 2$, define $\psi_j$ equal to $\ell_j^{-1/2}$ on the left half of $\mcI_j$, and equal to $-\ell_j^{-1/2}$ on the right half of $\mcI_j$, and $\psi_j(z) = 0$ for $z \notin \mcI_j$. With $\psi_1(z) = 1$, then $\{\psi_j\}_{j \in \mbN}$ form an orthonormal system in $\lt$. Let $f_X = f_Z = 1$ on $[0,1]$, and define their joint density for fixed $n$ by
\begin{align*}
    f_{XZ,n}(x,z) = 1 + \sqrt{c_\lambda} n^{-\delta} \sum_{j=2}^{\infty} j^{-\alpha/2}\phi_j(x)\psi_j(z).
\end{align*}
At any fixed $z$, at most one $\psi_j(z)$ is nonzero. If $z \in \mcI_j$, then $j^{-\alpha/2}|\psi_j(z)| = j^{-\alpha/2} \ell_j^{-1/2} = c^{-1/2}$. As $|\phi_j(x)| \leq \sqrt{2}$, it follows that
\begin{align*}
    \left| \sqrt{c_\lambda} n^{-\delta}\sum_{j=2}^{\infty} j^{-\alpha/2} \phi_j(x)\psi_j(z)\right| \leq \sqrt{\frac{2c_{\lambda}}{c}},
\end{align*}
so $0 < 1 - \sqrt{2c_{\lambda}/c} \leq f_{XZ,n}(x,z) \leq 1 + \sqrt{2c_{\lambda}/c} < 2$, and so $f_{XZ,n}$ is strictly positive and uniformly bounded. Both marginal densities remain uniform, as $\int_0^1\phi_j(x)dx = 0$ and $\int_0^1 \psi_j(z)dz = 0$ for every $j \geq 2$. Define the operator $K_n : \lt \to \lt$ such that
\begin{align*}
    (K_nh)(z) = \intu h(x) f_{XZ,n}(x,z)dx,
\end{align*}
so $T_n = K_n^*K_n$. By construction, $K_n\phi_1 = 1$, $K_n^*\psi_1 = 1$, and $K_n\phi_j = \sqrt{c_\lambda} n^{-\delta}j^{-\alpha/2}\psi_j$ and $K_n^*\psi_j = \sqrt{c_\lambda} n^{-\delta}j^{-\alpha/2}\phi_j$ for $j \geq 2$. Therefore, $T_n\phi_1 = 1$ and $T_n\phi_j = c_\lambda n^{-2\delta}j^{-\alpha}\phi_j$ for $j \geq 2$, which by definition gives $\lambda_{n,1} = 1$ and $\ljn = c_\lambda n^{-2\delta}j^{-\alpha}$ for $j \geq 2$. For $0 \leq \delta \leq 1/2$, let $m_n = \floor{An^{(1-2\delta)/(2\beta+\alpha)}}{}$ for some fixed $A \geq 1$, where $\floor{\cdot}{}$ denotes the floor function (and with $m_n = \floor{A}{} \geq 1$ fixed for $\delta=1/2$). For $\theta = (\theta_{m_n+1},\hdots,\theta_{2m_n}) \in \{0,1\}^{m_n}$, define
\begin{align*}
    \vp_{n,\theta}(x) = \omega \sum_{j = m_n+1}^{2m_n} \theta_j j^{-\beta}\phi_j(x)
\end{align*}
for some $0 < \omega \leq C_{\vp}$, such that every $\vp_{n,\theta}$ satisfies the imposed structural smoothness restriction. For fixed $n$, the alternative $\vp_{n,\theta}$ can be embedded in members of $\mcP(\alpha,\beta,\delta)$ by holding $\vp_{n,\theta}$ fixed across the rows of the corresponding triangular array by generating $Y = (K_k\vp_{n,\theta})(Z) + V$ for the $k$-th row.

Fix some $0 < \sigma_V^2 < C_Y$, and generate $Y$ conditional on $Z$ according to $Y = (K_n\vp_{n,\theta})(Z) + V$, for $V \sim N(0,\sigma_V^2)$ independent of $(X,Z)$. Let $P_{n,\theta}$ denote the joint distribution of an i.i.d. sample $\{(Y_i,X_i,Z_i)\}_{i=1}^n$ generated in this way, and let $\mbE_{n,\theta}$ denote expectation under $P_{n,\theta}$. Then,
\begin{align*}
    \mbE_{n,\theta}[Y|Z] = \omega \sqrt{c_\lambda} n^{-\delta} \sum_{j = m_n+1}^{2m_n} \theta_j j^{-(2\beta+\alpha)/2}\psi_j(Z).
\end{align*}
Define $U = Y - \vp_{n,\theta}(X)$. As the marginal distribution of $Z$ is uniform on $[0,1]$, and the marginal density is therefore one, $\mbE_{n,\theta}[\vp_{n,\theta}(X)|Z] = (K_n\vp_{n,\theta})(Z)$, and so $\mbE_{n,\theta}[U|Z] = 0$. As previously discussed, at any fixed $z$, $\psi_j(z)$ is nonzero for at most one $j$. If $z \in \mcI_j$, $\left|\mbE_{n,\theta}[Y|Z=z]\right| \leq \omega\sqrt{c_\lambda/c} \,j^{-\beta}$, which is uniformly bounded. As $V \sim N(0,\sigma_V^2)$, it therefore follows that $\mbE_{n,\theta}[Y^2|Z=z] \leq \sigma_V^2 + \mbE_{n,\theta}[Y|Z=z]^2$. As $\sigma_V^2 < C_Y$, $\omega$ can also be chosen sufficiently small such that $\mbE_{n,\theta}[Y^2|Z=z]$ is uniformly bounded by $C_Y$, and the same follows for $\mbE_{n,\theta}[Y^2]$.    

Now consider $\theta$ and $\theta^{(j)}$, which differ only in coordinate $j$. Their joint distribution of $(X,Z)$ is identical, and their conditional distributions of $Y$ have common variance $\sigma_V^2$ and means differing by $\omega \sqrt{c_\lambda} n^{-\delta} j^{-(2\beta+\alpha)/2} \psi_j(Z)$. Let $D_{\textup{KL}}(Q_1,Q_2)$ denote the Kullback-Leibler (KL) divergence between probability measures $Q_1$ and $Q_2$. For the $n$-sample distributions, then
\begin{align*}
    D_{\textup{KL}}\left(P_{n,\theta}, P_{n,\theta^{(j)}}\right) = \frac{\omega^2 c_\lambda}{2\sigma_V^2}n^{1-2\delta} j^{-(2\beta+\alpha)} \mbE_{n,\theta}[\psi_j(Z)^2] =  \frac{\omega^2 c_\lambda}{2\sigma_V^2}n^{1-2\delta} j^{-(2\beta+\alpha)},
\end{align*}
where the second equality follows as $Z$ is uniform and $\|\psi_j\| = 1$. Since $j\geq m_n+1 > A n^{(1-2\delta)/(2\beta+\alpha)}$, we have $n^{1-2\delta}j^{-(2\beta+\alpha)} < A^{-(2\beta+\alpha)}$, and hence every neighboring KL divergence is bounded above by $\frac{\omega^2 c_\lambda}{2\sigma_V^2 A^{2\beta+\alpha}}$. Therefore, a sufficiently small $0 < \omega \leq C_{\vp}$ ensures that the moment restriction is satisfied and the neighboring KL divergences are bounded above by some fixed $0 < \eta < 2$. Pinsker's inequality \citep{tsybakov2009introduction} then gives
\begin{align}\label{eq tvbound}
    \textup{TV}\left(P_{n,\theta}, P_{n,\theta^{(j)}}\right) \leq \sqrt{\frac{\eta}{2}} < 1,
\end{align}
where $\textup{TV}(Q_1,Q_2)$ denotes the total variation distance between probability measures $Q_1$ and $Q_2$. For any $\tilde{\vp}$, define an associated binary estimator of coordinate $j$ by setting $\hat{\theta}_j = 1$ if $\la \tilde{\vp}, \phi_j \ra \geq \omega j^{-\beta}/2$, $\hat{\theta}_j = 0$ otherwise. As $\hat{\theta}_j \neq \theta_j$ implies $|\la \tilde{\vp} - \vp_{n,\theta}, \phi_j \ra| \geq \omega j^{-\beta}/2$, orthonormality gives
\begin{align*}
    \norm{\tilde{\vp} - \vp_{n,\theta}}^2 \geq \frac{\omega^2}{4} \sum_{j = m_n+1}^{2m_n} j^{-2\beta}1(\hat{\theta}_j \neq \theta_j),
\end{align*}
and since $j \leq 2m_n$, $\norm{\tilde{\vp} - \vp_{n,\theta}}^2 \geq (\omega^2/4)(2m_n)^{-2\beta}d_H(\hat{\theta}, \theta)$, where $d_H(\cdot,\cdot)$ denotes the Hamming distance. By Assouad's Lemma \citep{tsybakov2009introduction} and \eqref{eq tvbound}, $\inf_{\hat{\theta}} \sup_{\theta} \mbE_{n,\theta}[d_H(\hat{\theta}, \theta)] \geq (1-\sqrt{\eta/2})m_n/2$,
so there exists some constant $C'>0$ such that $\inf_{\tilde{\vp}}\sup_{\theta} \mbE_{n,\theta} [\norm{\tilde{\vp} - \vp_{n,\theta}}^2] \geq C' m_n^{-(2\beta-1)}$. Since $m_n \asymp n^{(1-2\delta)/(2\beta+\alpha)}$, it therefore follows that there exists $C''>0$ such that
\begin{align*}
    \inf_{\tilde{\vp}}\sup_{P\in\mcP(\alpha,\beta,\delta)}\, \mbE_{P_n}\left[\norm{\tilde{\vp}-\vp_P}^2\right] \geq \inf_{\tilde{\vp}}\sup_{\theta} \mbE_{n,\theta}\left[\norm{\tilde{\vp} - \vp_{n,\theta}}^2\right] \geq C''n^{-(1-2\delta)[(2\beta-1)/(2\beta+\alpha)]}. \tag*{\QEDB}
\end{align*}
\end{proof}
\textbf{Remark.} At $\delta=1/2$, Theorem \ref{thm minimax} establishes that no estimator is uniformly mean-square consistent over $\mcP(\alpha,\beta,1/2)$. However, this can be extended easily to uniform consistency in the standard sense of convergence in probability. Take $A = 1$ and choose $\omega > 0$ as above. Then, $m_n = 1$ for every $n$, so the two alternatives are fixed members of $\mcP(\alpha, \beta, 1/2)$, with $L^2$-separation $\omega 2^{-\beta}$. Convergence in probability would imply that the test choosing the nearer structural function has both error probabilities converging to zero, but the total variation bound gives that their sum is at least $1 - \sqrt{\eta/2}$.

\begin{proof}[Proof of Theorem \ref{thm tikhonov lower bound}]
The supremum in \eqref{eq tik lower} is at least as large as the MISE under any single member of $\mcP(\alpha,\beta,\delta)$. It is therefore sufficient to find one member and a constant $C>0$ such that, for all sufficiently large $n$, $\mbE[\norm{\hat{\vp}_a-\vp}^2]\geq C\rho_n$ for every $a>0$. Let $C$ denote a generic positive constant, whose value may change. Take the joint density $f_{XZ,n}$ and the operator $K_n$ from the proof of Theorem \ref{thm minimax}. Let $\vp_1=0$ and $\vp_j=\omega j^{-\beta}$ for $j\geq2$, where $0<\omega\leq C_\vp$, and generate $Y=(K_n\vp)(Z)+V$, where $V\sim N(0,\sigma_V^2)$ is independent of $(X,Z)$ and $0<\sigma_V^2<C_Y$. As in that proof, at most one $\psi_j(z)$ with $j\geq2$ is nonzero at any fixed $z$, so $|(K_n\vp)(z)|\leq\omega\sqrt{c_\lambda/c}$. The moment bounds therefore hold for sufficiently small $\omega$, and this data-generating process belongs to $\mcP(\alpha,\beta,\delta)$. Since $Z$ is uniform and $V$ is independent of $Z$,
\begin{align*}
    \sigma_{n,j}^2\geq\mbE\left[\mbV(Yg_{n,j}(Z)|Z)\right]=\sigma_V^2\intu g_{n,j}^2(z)dz=\sigma_V^2\ljn.
\end{align*}
Write the MISE as $\mbE[\norm{\hat{\vp}_a-\vp}^2]=V_n(a)+B_n(a)$, where
\begin{align*}
    V_n(a)=\frac{1}{n}\sumjinf\frac{\sigma_{n,j}^2}{(\ljn+a)^2},\,\,\,
    B_n(a)=\sumjinf\frac{a^2\vp_j^2}{(\ljn+a)^2}.
\end{align*}
We first bound both terms below at the $a_n$ given in Theorem \ref{thm saturated convergence rates}. Let $t_n=a_nn^{2\delta}$ and $J=\floor{(c_\lambda/t_n)^{1/\alpha}}{}$. Since $\delta<1/2$, $t_n\to0$ and so $J\to\infty$. As $\ljn=c_\lambda n^{-2\delta}j^{-\alpha}$ for $j\geq2$, it follows that $\ljn\geq a_n$ and $(\ljn+a_n)^2\leq4\ljn^2$ for $2\leq j\leq J$. Therefore, for all sufficiently large $n$,
\begin{align*}
    V_n(a_n)&\geq\frac{\sigma_V^2}{4n}\sum_{j=2}^J\frac{1}{\ljn}
    =\frac{\sigma_V^2}{4c_\lambda}n^{-(1-2\delta)}\sum_{j=2}^Jj^\alpha
    \geq Cn^{-(1-2\delta)}t_n^{-(\alpha+1)/\alpha},\\
    B_n(a_n)&\geq\frac{a_n^2}{4}\sum_{j=2}^J\frac{\vp_j^2}{\ljn^2}
    =\frac{\omega^2t_n^2}{4c_\lambda^2}\sum_{j=2}^Jj^{2\alpha-2\beta}
    \geq
    \begin{cases}
        Ct_n^2 &\textup{ if } \beta>\alpha+1/2,\\
        Ct_n^2\log(n) &\textup{ if } \beta=\alpha+1/2,
    \end{cases}
\end{align*}
where the case $\beta=\alpha+1/2$ follows as $\sum_{j=2}^J j^{-1}\geq C\log(J)$ and $\log(J)/\log(n)\to(1-2\delta)/(3\alpha+1)>0$. Substituting $t_n\asymp n^{-(1-2\delta)\alpha/(3\alpha+1)}$ if $\beta>\alpha+1/2$, and $t_n\asymp n^{-(1-2\delta)\alpha/(3\alpha+1)}$ $\times(\log(n))^{-\alpha/(3\alpha+1)}$ if $\beta=\alpha+1/2$, gives $V_n(a_n)\geq C\rho_n$ and $B_n(a_n)\geq C\rho_n$.

Now consider any $a>0$. Each term of $V_n(a)$ is decreasing in $a$, and each term of $B_n(a)$ is nondecreasing in $a$. Hence, if $a\leq a_n$, the MISE is at least $V_n(a)\geq V_n(a_n)\geq C\rho_n$, and if $a>a_n$, it is at least $B_n(a)\geq B_n(a_n)\geq C\rho_n$. As $C$ does not depend on $a$, this gives \eqref{eq tik lower}. \QEDB
\end{proof}

\begin{proof}[Proof of Theorem \ref{thm estimated T}]
Let $C<\infty$ denote a generic positive constant, whose value may change, and let $\Delta=\hat{G}-G$. By Assumption \ref{as triangular} and orthonormality, for any fixed $u,v\in\mbR^m$,
\begin{align*}
    \mbE[\|\hat{\xi}-\xi\|^2]\leq C\frac{m}{n}, \,\,\,
    \mbE[\|\Delta u\|^2]+\mbE[\|\Delta'v\|^2]\leq C\frac{m}{n}(\|u\|^2+\|v\|^2).
\end{align*}
These follow from $\mbE[q_j^2(Z)Y^2]\leq C_YC_Z$, $\mbE[q_j^2(Z)(p(X)'u)^2]\leq C_{XZ}\|u\|^2$ and the analogous bound with $p$ and $q$ interchanged. Also, $\|\vp\|^2\leq C_\vp^2\sumjinf j^{-2\beta}<\infty$.

For (i), let $D$ and $F$ denote the orthogonal projections onto the spans of the right and left singular vectors of $\hat{G}$, respectively, corresponding to singular values below $c_\sigma s_m/2$. Define
\begin{align*}
    M=\sup_{\|u\|=1}\max\{(\mbE[\|Du\|^2])^{1/2},(\mbE[\|Fu\|^2])^{1/2}\}.
\end{align*}
For a fixed unit vector $u$, let $v=(G')^{-1}u$. Since $D\hat{G}'=\hat{G}'F$, we have $Du=\hat{G}'Fv-D\Delta'v$. By Minkowski's inequality and \eqref{estT2},
\begin{align*}
    (\mbE[\|Du\|^2])^{1/2}
    &\leq \frac{c_\sigma s_m}{2}(\mbE[\|Fv\|^2])^{1/2}+(\mbE[\|\Delta'v\|^2])^{1/2}\\
    &\leq \left(\frac{c_\sigma s_m}{2}M+C\sqrt{m/n}\right)\|v\|
    \leq \frac{M}{2}+C\frac{\sqrt{m/n}}{s_m}.
\end{align*}
The same argument applies to $Fu$ with $v=G^{-1}u$. Taking the supremum gives $M^2\leq Cm/(ns_m^2)$. Also,
\begin{align*}
    \tvp_{J_n}-\Pi_p\vp=\hat{G}^\dagger(\hat{\xi}-\hat{G}\Pi_p\vp)-D\Pi_p\vp, \,\,\,
    \|\hat{G}^\dagger\|_{\textup{op}}\leq 2/(c_\sigma s_m).
\end{align*}
Since $\xi-G\Pi_p\vp=\Pi_qK_n(I-\Pi_p)\vp$, the moment bounds and \eqref{estT2} give
\begin{align*}
    \mbE[\|\hat{\xi}-\hat{G}\Pi_p\vp\|^2]\leq C(m/n+s_m^2m^{1-2\beta}).
\end{align*}
Using $\mbE[\|D\Pi_p\vp\|^2]\leq M^2\|\vp\|^2$ and \eqref{estT1}, we obtain
\begin{align*}
    \mbE\left[\|\tvp_{J_n}-\vp\|^2\right]\leq C\left(\frac{m^{\alpha+1}}{n^{1-2\delta}}+m^{1-2\beta}\right).
\end{align*}
Substituting $m=J_n$ gives (i), as in \eqref{eq series rate unbalanced}.

For (ii), write $a=a_n$, $\vpa=(T_n+aI)^{-1}r_n$, $v=K_n(\vp-\vpa)$ and $R=(\hat{T}_m+aI)^{-1}$. Then, $K_n^*v=a\vpa$, $\|\vpa\|\leq\|\vp\|$ and $\|v\|^2\leq a\|\vp\|^2$ by the spectral expansion. It follows that
\begin{align*}
    \tvp_{a_n}-\Pi_p\vpa
    &=R\hat{G}'[\hat{\xi}-\xi-\Delta \Pi_p\vpa+\Pi_qK_n(I-\Pi_p)\vpa]\\
    &\quad+R\Delta'\Pi_qv-R\Pi_pK_n^*(I-\Pi_q)v.
\end{align*}
Since $\|R\|_{\textup{op}}\leq 1/a$, the moment bounds give
\begin{align*}
    \mbE[\|R\Delta'\Pi_qv\|^2]\leq C\frac{m}{na^2}\|v\|^2\leq C\frac{m}{na}.
\end{align*}
By \eqref{estT3}, both $\|K_n(I-\Pi_p)\|_{\textup{op}}$ and $\|(I-\Pi_q)K_n\|_{\textup{op}}$ are at most $Cs_m$. Hence, as $s_m^2\leq a$,
\begin{align*}
    \|R\Pi_pK_n^*(I-\Pi_q)v\|
    &\leq a^{-1}\|(I-\Pi_q)K_n\|_{\textup{op}}^2\|\vp-\vpa\|\leq C\|\vp-\vpa\|,\\
    \|R\hat{G}'\Pi_qK_n(I-\Pi_p)\vpa\|
    &\leq \frac{Cs_m}{2\sqrt{a}}\|(I-\Pi_p)\vpa\|\leq C\|(I-\Pi_p)\vpa\|,
\end{align*}
where the second line uses $\|R\hat{G}'\|_{\textup{op}}\leq 1/(2\sqrt{a})$. Combining these inequalities with the moment bounds, \eqref{estT1} and $\|(I-\Pi_p)\vpa\|\leq\|(I-\Pi_p)\vp\|+\|\vp-\vpa\|$ gives
\begin{align*}
    \mbE\left[\|\tvp_{a_n}-\vp\|^2\right]\leq C\left(\frac{m}{na}+m^{1-2\beta}+\|\vpa-\vp\|^2\right).
\end{align*}
For $\delta<1/2$, the first term is of the order in \eqref{eq intvar bound}, and $m^{1-2\beta}\leq (a n^{2\delta})^{(2\beta-1)/\alpha}$. Thus, the last two terms satisfy the squared bias bounds in the proofs of Theorems \ref{thm main convergence rates} and \ref{thm saturated convergence rates}. At $\delta=1/2$, $a\asymp n^{-1}$ and $m=O(1)$, so the bound is $O(1)$. All constants in (i) and (ii) are uniform over $\mcP_{\textup{est}}(\alpha,\beta,\delta)$. \QEDB
\end{proof}

\newpage

\section{Monte Carlo validation table}\label{sec validation}

\begin{table}[htbp]
\centering
\footnotesize
\begin{threeparttable}
\caption{Monte Carlo validation of the exact MISE ($\times 10^{3}$)}
\label{table validation}
\setlength{\tabcolsep}{5pt}
\begin{tabular}{@{}crrrrrrrrr@{}}
\toprule
& & \multicolumn{4}{c}{Panel A: $(\alpha,\beta)=(2,1)$} & \multicolumn{4}{c}{Panel B: $(\alpha,\beta)=(1.2,2)$} \\
\cmidrule(lr){3-6}\cmidrule(l){7-10}
& & \multicolumn{2}{c}{Series} & \multicolumn{2}{c}{Tikhonov} & \multicolumn{2}{c}{Series} & \multicolumn{2}{c}{Tikhonov} \\
\cmidrule(lr){3-4}\cmidrule(lr){5-6}\cmidrule(lr){7-8}\cmidrule(l){9-10}
$\delta$ & $n$ & Exact & Simulated & Exact & Simulated & Exact & Simulated & Exact & Simulated \\
\midrule
0 & 200 & 75.2 & 75.5 & 79.6 & 79.8 & 10.9 & 10.8 & 26.9 & 26.9 \\
 & 500 & 59.9 & 59.9 & 61.7 & 61.9 & 4.86 & 4.85 & 17.6 & 17.7 \\
 & 1000 & 48.9 & 48.7 & 51.0 & 51.1 & 2.85 & 2.79 & 12.7 & 12.7 \\
 & 2000 & 41.7 & 41.4 & 42.2 & 42.3 & 1.85 & 1.83 & 9.11 & 9.10 \\
\addlinespace[3pt]
0.2 & 200 & 149.2 & 152.0 & 123.3 & 123.5 & 11.7 & 11.7 & 18.9 & 19.1 \\
 & 500 & 112.5 & 112.6 & 109.8 & 109.6 & 11.4 & 11.4 & 14.2 & 14.2 \\
 & 1000 & 95.6 & 95.8 & 100.0 & 99.9 & 11.2 & 11.2 & 12.1 & 12.1 \\
 & 2000 & 84.5 & 84.2 & 90.5 & 90.2 & 11.2 & 11.2 & 10.7 & 10.7 \\
\addlinespace[3pt]
0.4 & 200 & 165.4 & 165.4 & 156.2 & 156.4 & 11.7 & 11.7 & 14.9 & 14.8 \\
 & 500 & 164.9 & 164.9 & 153.9 & 154.3 & 11.4 & 11.4 & 12.6 & 12.6 \\
 & 1000 & 164.8 & 164.8 & 152.4 & 153.3 & 11.2 & 11.2 & 11.8 & 11.8 \\
 & 2000 & 164.7 & 164.7 & 150.8 & 151.7 & 11.2 & 11.2 & 11.4 & 11.4 \\
\addlinespace[3pt]
0.5 & 200 & 165.4 & 165.4 & 162.0 & 162.3 & 11.7 & 11.7 & 13.7 & 13.8 \\
 & 500 & 164.9 & 164.9 & 161.4 & 161.6 & 11.4 & 11.4 & 12.1 & 12.2 \\
 & 1000 & 164.8 & 164.8 & 161.2 & 161.3 & 11.2 & 11.2 & 11.6 & 11.6 \\
 & 2000 & 164.7 & 164.7 & 161.1 & 161.3 & 11.2 & 11.2 & 11.3 & 11.3 \\
\bottomrule
\end{tabular}
\begin{tablenotes}[flushleft]
\footnotesize
\item \textit{Notes:} Data-generating process of Section \ref{sec numerical} with expansions truncated at $L=50$. Exact values are computed as in Table \ref{table MISE}. 10,000 repetitions are used per parameter configuration. Both estimators use the exact-oracle $J$ and $a$. Simulation standard errors are not reported here for space considerations but are stored in the output files of the replication package.
\end{tablenotes}
\end{threeparttable}
\end{table}

\end{document}